\pdfoutput=1
\documentclass[letterpaper,twocolumn,10pt]{article}

\providecommand{\papermode}{arxiv}
\newif\ifcomments
\newif\ifpaperarxiv
\newif\ifpaperosdi
\newif\ifpaperosdicameraready
\newif\ifshowauthors
\ExplSyntaxOn
\str_case_e:nnF {\papermode}
    {
        {osdi-submission}   {\paperosditrue}
        {osdi-camera-ready} {\paperosditrue\paperosdicamerareadytrue\showauthorstrue}
        {arxiv}             {\paperarxivtrue\showauthorstrue}
        {draft}             {\commentstrue\showauthorstrue}
    }
    {\PackageError{paper}{Unknown~paper~mode~'\papermode'}{Choose~osdi-submission,~osdi-camera-ready,~arxiv,~or~draft.}}
\ExplSyntaxOff

\ifpaperosdi
    \newcommand{\experimentaldetails}{the supplementary material}
\else
    \newcommand{\experimentaldetails}{\autoref{app:experimental-details}}
\fi

\newcommand{\papertitle}{Lean Mean Tracing Machines: Continuous Validation of the Confidential Consortium Framework%
    \ifpaperosdi\space(Operational Systems)\fi}
\providecommand{\paperauthors}{%
    {\rm Heidi Howard, Chris Jensen, Amaury Chamayou, Edward Ashton}\\
    Azure Research, Microsoft
}
\providecommand{\pdfauthorlist}{Heidi Howard, Chris Jensen, Amaury Chamayou, Edward Ashton}
\usepackage{usenix-2020-09}
\ifpaperosdicameraready
\else
\fi
\hypersetup{pdfauthor={\ifshowauthors\pdfauthorlist\fi},pdftitle={\papertitle}}

\usepackage{xcolor}
\usepackage{enumerate}
\usepackage{hyperref}
\usepackage{xspace}
\usepackage{tlatex}
\usepackage{multirow}
\usepackage{graphicx}
\usepackage{tikz}
\usetikzlibrary{arrows.meta,decorations.pathreplacing}
\usepackage{siunitx}
\usepackage{booktabs}
\usepackage{tabularx}
\newcolumntype{Y}[1]{>{\hsize=#1\hsize\linewidth=\hsize\raggedright\arraybackslash}X}
\usepackage{amssymb}
\usepackage{caption,subcaption}
\usepackage{listings}
\newcommand{\leanlistingskip}{0.8\baselineskip}
\lstdefinestyle{lean}{
	basicstyle=\footnotesize\ttfamily,
	columns=fullflexible,
	keepspaces=true,
	showstringspaces=false,
	breaklines=true,
	breakatwhitespace=true,
	numbers=left,
	numberstyle=\scriptsize\color{gray},
	numbersep=7pt,
	firstnumber=1,
	numberblanklines=false,
	linewidth=\linewidth,
	xleftmargin=18.3pt,
	xrightmargin=4.3pt,
	frame=single,
	framerule=0.3pt,
	framesep=4pt,
	framexleftmargin=14pt,
	rulecolor=\color{gray!35},
	backgroundcolor=\color{gray!4},
	aboveskip=\leanlistingskip,
	belowskip=\leanlistingskip,
	captionpos=b,
	morekeywords={import,namespace,inductive,where,deriving,structure,def,private,theorem,lemma,variable,abbrev,axiom,example,open,by,exact,sorry,if,then,else,fun,forall,end},
	keywordstyle=\color{blue!60!black}\bfseries,
	morekeywords=[2]{Type,Prop,Nat,Fin,Option,List},
	keywordstyle=[2]\color{teal!65!black},
	commentstyle=\color{green!40!black},
	stringstyle=\color{red!60!black},
	morecomment=[l]{--},
	morecomment=[n]{/-}{-/},
	literate={∀}{{$\forall$}}1 {→}{{$\rightarrow$}}1
		{∧}{{$\land$}}1 {↦}{{$\mapsto$}}1
		{∈}{{$\in$}}1 {∉}{{$\notin$}}1 {∨}{{$\lor$}}1 {¬}{{$\lnot$}}1,
	morestring=[b]"
}
\newenvironment{leanlisting}[1][]{\lstset{style=lean,#1}}{}
\usepackage{enumitem}

\makeatletter
\renewcommand{\sectionautorefname}{\S\@gobble}
\renewcommand{\subsectionautorefname}{\S\@gobble}
\renewcommand{\subsubsectionautorefname}{\S\@gobble}
\makeatother

\setboolean{shading}{true}

{}
\newcommand{\tlaplus}{TLA\textsuperscript{\textup{+}}\xspace}

\newtheorem{property}{Property}

\newcommand{\compress}{%
    \setlength{\floatsep}{8pt plus 2pt minus 2pt}%
    \setlength{\textfloatsep}{10pt plus 2pt minus 2pt}%
    \setlength{\intextsep}{10pt plus 2pt minus 2pt}%
    \setlength{\dblfloatsep}{8pt plus 2pt minus 2pt}%
    \setlength{\dbltextfloatsep}{10pt plus 2pt minus 2pt}%
    \captionsetup{skip=7pt}%
    \renewcommand{\leanlistingskip}{0.4\baselineskip}%
}
\ifpaperosdi
    \compress
\fi

\begin{document}
\title{\papertitle}
\ifshowauthors
    \author{\paperauthors}
\else
    \author{}
\fi

\maketitle

\begin{abstract}
	Distributed systems are notoriously difficult to design and implement correctly because they require careful reasoning about concurrency, partial failures, and asynchronous communication.
	The Confidential Consortium Framework (CCF), an open-source platform for developing trustworthy and reliable cloud applications, is no exception to these challenges.
	
	This paper reports our experience applying smart casual verification, which combines formal specification and mechanized proofs with automated testing, to build confidence in the correctness of CCF's design and implementation.
	Our approach uses specifications in Lean, AI agents to construct machine-checked proofs of protocol properties, and trace validation connecting the specifications to the production code.
	Traditionally, formal methods have required substantial time and domain expertise, rendering them infeasible for many existing production distributed systems.
	In contrast, we have found that we can efficiently model CCF's distributed protocols such that agents are able to prove their correctness with relative ease: proof generation takes just a couple of hours and proof repair takes minutes.
	We have integrated our approach into CCF's continuous integration (CI) pipeline, where trace validation continuously enforces that the implementation remains aligned with specifications and that any substantive changes are accurately reflected in verified properties before they can be merged.
	This effort uncovered seven implementation bugs not found by our earlier verification efforts.
\end{abstract}

\section{Introduction}\label{sec:intro}

Microsoft's Confidential Consortium Framework (CCF)~\cite{Howard23,CCF} is a general-purpose platform for developing trustworthy and highly available cloud applications.
CCF combines centralized compute with decentralized trust, supporting deployment on untrusted cloud infrastructure and transparent governance by mutually untrusted parties.
CCF achieves these ambitious goals by leveraging hardware-based trusted execution environments (TEEs) for remotely verifiable confidentiality and code integrity~\cite{Russinovich21,Russinovich24}, coupled with state machine replication backed by an auditable, immutable log for data integrity and high availability.
CCF is trusted in production by services such as Microsoft's Signing Transparency service~\cite{SigningTransparency} and Azure Confidential Ledger~\cite{ACL}.
The latter is a tamper-proof append-only ledger used to store critical data, such as digests for integrity protection with SQL Server~\cite{Antonopoulos2020,SQLLedger} and Azure Immutable Blob Storage~\cite{ACL-blobs}.
Given the critical role CCF plays in ensuring the integrity and confidentiality of data for these applications and more~\cite{PDO,did-ccf,privacy-sandbox,Jeffery24,DelignatLavaud25}, it is paramount to rigorously examine the correctness of its distributed protocols~\cite{Delignat23}.
CCF continues to evolve (averaging 44 PRs merged per week); verification must therefore be an incremental and continuous process embedded in the development workflow that keeps pace with implementation changes, rather than a one-off exercise.

We have previously reported on our experience of verifying CCF~\cite{Howard25} by formalizing some of its distributed protocols in \tlaplus~\cite{SpecifyingSystems,Lamport94}, model checking key correctness properties, and using trace validation to check the conformance of execution traces against the formal specifications.
However, our approach was not without its limitations, most notably that it depended on explicit-state model checking~\cite{yu:tlc}, which proved to be computationally expensive, particularly for CCF's distributed consensus protocol.
We took steps to mitigate this, but it remained a significant limiting factor in the scalability of our verification efforts.

In 2026, Lean~\cite{Moura21}, a dependently typed proof assistant, started making headlines for agent-constructed proofs of fundamental mathematical results~\cite{MathIncSpherePacking26,AxiomPrimeGaps26,AnthropicFLT26}.
After some initial experimentation, we found that we could represent CCF's distributed protocols directly in Lean and use agentic proof automation to prove their key correctness properties.
This early success led us to switch entirely to Lean for the formal verification of CCF, and in the process, we found critical safety bugs that had not been uncovered by our earlier verification efforts~\cite{Howard25}.
At the time of writing, examples of Lean's use in existing distributed systems are limited, despite its growing popularity in mathematics and other software verification domains~\cite{Hietala24LeanVerified,Ho26AeneasRustLean,Kohli26AlphaProofCode}.
This motivated us to share our experience in this paper.

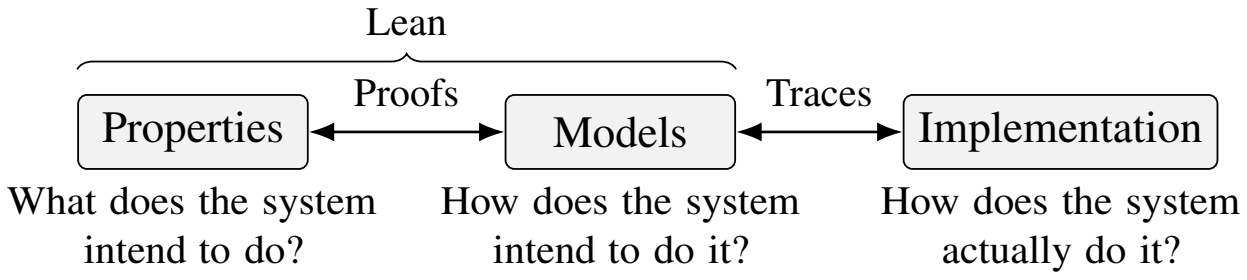
\begin{figure}[t]
    \centering
    \resizebox{\linewidth}{!}{\begin{tikzpicture}[
    font=\small,
    service/.style={draw, fill=gray!10, rounded corners=2pt, minimum width=1.8cm,
        minimum height=0.58cm, font=\normalsize, align=center},
    question/.style={align=center, anchor=north, text width=3.15cm,
        inner sep=0pt},
    link/.style={Latex-Latex, semithick}
]
    \node[service] (properties) at (1.5,0) {Properties};
    \node[service] (models) at (4.85,0) {Models};
    \node[service] (production) at (8.3,0) {Implementation};

    \node[question] at (1.5,-0.42)
        {What does the system\\intend to do?};
    \node[question] at (4.85,-0.42)
        {How does the system\\intend to do it?};
    \node[question] at (8.3,-0.42)
        {How does the system\\actually do it?};

    \draw[link] (properties.east) -- node[above=2pt] {Proofs} (models.west);
    \draw[link] (models.east) -- node[above=2pt] {Traces} (production.west);

    \draw[decorate, decoration={brace, amplitude=3.5pt}]
        ([yshift=5.5pt]properties.north west) --
        node[midway, above=4pt] {Lean}
        ([yshift=5.5pt]models.north east);
\end{tikzpicture}}
    \caption{Verification overview for CCF. Lean proofs verify unbounded properties of state-transition models; trace validation checks implementation runs against the same models.}
    \label{fig:verification-overview}
\end{figure}

The paper summarizes our experience with verifying the correctness guarantees of the distributed protocols in CCF, a large-scale, production distributed system, using our Lean Mean Tracing Machines---state-transition models and deterministic trace validation written in Lean.\footnote{The name is a play on the original name for the George Foreman Grill, the ``Lean Mean Fat-Reducing Grilling Machine''~\cite{george-foreman-grill}.}
We prove key correctness properties across distributed nodes, handling asynchrony, concurrency, and nondeterminism in the order in which events, such as timeouts and message delivery, occur, as well as expected failures, such as node crashes and message loss.
Our formal specifications in Lean~\cite{CCF-Lean} act as compact and unambiguous documentation of CCF's behavior for potential users (and their agents), and such a specification also offers a succinct mechanism to communicate changes to these guarantees.
\autoref{fig:verification-overview} summarizes how proofs and traces connect properties, models, and implementation.

Following a reasoning style inspired by \tlaplus, we write our specifications in Lean as state transition systems that define the possible states and the actions that can change them.
We model four protocols: distributed consensus with dynamic reconfiguration, disaster recovery, client consistency, and transactional key-value semantics.
Across these models, Lean checks agent-written proofs of 69 properties, and in continuous integration (CI), we use the same models to validate 316 traces from CCF's production code in 14.5~s, with these traces covering 84\% of the relevant C++ lines (\autoref{subsec:trace_results}).
This effort uncovered seven implementation bugs (for example, a follower could commit unverified log entries, and a read-only transaction could complete without a consistent snapshot), as well as two errors in our earlier \tlaplus{} specifications (\autoref{subsec:lean_bugs}).
Despite the comprehensive formalization, our experiments demonstrate that proof generation and repair are remarkably lightweight: for our most complex model, consensus, on the order of 2 hours and \$23 to generate the proofs from scratch, and only 20 minutes and \$3 to repair them.
It is thus feasible for our verification to keep up with the accelerating pace of AI-assisted engineering.

\section{Changing Verification Landscape}\label{sec:approach}

Full formal verification of distributed systems has been successfully applied in various research projects~\cite{Wilcox15,hackettCompilingDistributedSystem2023,Hawblitzel17,Hance20}, for instance, by synthesizing an executable implementation from a formally proven specification.
Unfortunately, while formal verification is a powerful tool, it requires a significant upfront investment in time and expertise.
When we began our verification efforts, the implementation was already 63 kLoC in C++.
Moreover, since the project started nine years ago, we have invested significantly in adding functionality, improving performance, and supporting new hardware (such as AMD SEV-SNP~\cite{SEV-SNP}).
We thus wanted our verification efforts to incrementally build upon that existing investment, rather than impose a fresh implementation.
We already used traditional testing techniques (\emph{casual verification}), but needed an approach that was more rigorous and complete.
We therefore adopted \emph{smart casual verification}~\cite{Howard25}, a pragmatic yet systematic approach to verification that combines the rigor of formal methods with the ease of use and flexibility of more casual methods.
We used a detailed \tlaplus specification~\cite{CCF-TLA}, \textit{tied} to the existing production implementation using \textit{trace validation}, and found six subtle bugs in the design and implementation of CCF's distributed protocols before they could cause issues in production~\cite{Howard25}.

Despite our successes with \tlaplus, we continued to battle with the state-space explosion inherent to model checking a complex distributed system.
Exhaustive model checking therefore required state constraints to terminate, verifying only that bounded subset rather than the full specification.
Furthermore, running exhaustive model checking in CCF's CI pipeline required very aggressive state constraints to ensure reasonable runtimes, particularly after the consensus specification was updated to describe reconfiguration accurately~\cite{Howard25}.
We developed an extension to our specifications for simulation (weighted random exploration) as a lightweight alternative to exhaustive state exploration and incorporated it into our CI.
However, it did not obviously catch more issues than model checking, and it was difficult to quantify coverage of the state space explored by simulation, making it challenging to reason about the thoroughness of our verification efforts.
We sometimes found updating the specification to be challenging, as we needed to consider how changes impacted model checking performance as well as the clarity of the specification itself.
There was a difficult tension between modeling at a high level of abstraction, which makes model checking easier, and modeling at a lower level of abstraction, which is necessary for meaningful trace validation and for detecting subtle bugs, for instance, in the reconfiguration logic of the distributed consensus protocol.
Fundamentally, our specifications are unbounded, meaning there is always the possibility of a new transaction being proposed, a timeout triggering a new election, or a node joining or leaving the network.
We experimented with symbolic checking of our specifications~\cite{Konnov19}, which did not scale, particularly for the consensus protocol, and still required checking only concrete instances of the system, e.g., specific cluster sizes.
We wanted machine-checked proofs of correctness for our distributed protocols but had neither the time nor the expertise to achieve (and maintain) this.

Recently, the automated reasoning landscape has significantly evolved.
We found that agents can now write machine-checked proofs covering the full infinite state space of our complex protocols, without requiring formal verification experts to hand-craft the proofs.
These formal proofs provide comprehensive guarantees that can be efficiently verified within the constraints of a CI pipeline.
Moreover, we needed to rerun model checking from scratch for each specification change, whereas agents can incrementally repair formal proofs as the system evolves.

We opted for Lean as our proof assistant due to recent breakthroughs in agent-driven proofs, its expressive type system, powerful automation capabilities, and active community support.
\tlaplus{} has its own proof system~\cite{Cousineau2012a}; however, we felt that Lean would be better suited to agentic proofs due to wider availability of training data and more advanced automation support.
We also decided to encode our distributed protocols directly in Lean, instead of relying on translation from an external specification language like \tlaplus{}, to avoid introducing an additional trusted component.

\section{CCF}\label{sec:ccf}

The Confidential Consortium Framework (CCF) combines trusted execution with state machine replication (SMR)~\cite{Schneider90} and programmable governance to support confidential, auditable cloud applications.
Application code executes inside trusted execution environments, while a replicated transaction log maintains a consistent history across nodes despite crashes and network faults.
CCF assumes that the node operators, host OS, hypervisor, network, and storage may be malicious; confidentiality and integrity therefore cannot rely on the infrastructure alone.
An append-only log records application and governance transactions, allowing the service's history to be audited and recovered.
We now summarize the aspects of CCF relevant to our verification efforts; further details appear in~\cite{Howard23,CCFdocs}.

CCF uses a crash-fault-tolerant consensus protocol derived from Raft~\cite{Ongaro14}.
A leader replicates an ordered log to followers, and elections use increasing terms and majority voting to select a leader whose log preserves committed history.
The central safety requirement is:
\begin{property}[Commit Safety]\label{prop:smr}
	If a node has committed a log entry at a given index, no other node will ever commit a different log entry for the same index.
\end{property}
CCF extends Raft to support auditability, efficient replication, and changes of membership; the subtle interactions between these extensions motivate our verification.

For auditability, leaders periodically sign the root of a Merkle tree over the transaction history~\cite{Merkle87}.
An application transaction is considered committed only once a subsequent signature transaction has committed.
Nodes exchange unidirectional messages rather than RPCs, so replies must be handled without assuming reliable or ordered delivery or a one-to-one association with outstanding requests.
CCF pipelines replication by advancing a follower's \textsc{SentIndex} when sending \textsc{AppendEntries} and uses negative acknowledgments to find an agreement point and efficiently repair divergent logs.
These optimizations require care when handling delayed responses and rolling back uncommitted state.

Membership changes are transactions that update the governance map of nodes and are ordered in the same log as application transactions.
Committing a reconfiguration requires quorums in both the previous and new configurations.
A removed node cannot permanently retire until a further retirement transaction commits, ensuring that future leaders know it is no longer needed.
Unlike a failed node in ordinary Raft, a failed CCF node is replaced by a new node identity through reconfiguration rather than restarted from potentially rolled-back local storage~\cite{CCFdocs}.
CCF also includes extensions for an isolated leader to step down without a quorum and for a retiring leader to prompt a successor's election.

If too many nodes become unavailable for consensus to make progress, operators and consortium members can recover the service into a new network using a surviving log and, optionally, a snapshot~\cite{CCFdocs}.
Recovery first replays the public portion of the log to reconstruct governance state and establish a public-only network.
Members approve the recovered configuration through governance and submit recovery shares; reaching the configured recovery threshold enables reconstruction of the secrets needed to decrypt and replay the log's private portion.
The recovered service has a new service identity, which must be distributed to clients.

Unlike ordinary leader election or live reconfiguration, disaster recovery (DR) cannot rely on participation by the old service's quorum.
The recovery transaction removes the previous service's nodes from the recovered configuration without the normal retirement sequence.
Correctness therefore requires preserving the recovered committed history while replacing membership and restoring private state consistently with public state.
Log selection matters: surviving logs may come from different uncommitted forks, so the recovery protocol follows the election rule and aims to restore the log from the highest term with the highest recovered signed sequence number.
Disaster recovery is seldom considered in formal verification efforts, which typically assume that no more than $f$ nodes fail, where $f$ is the protocol's fault tolerance bound.
Like our consensus protocol, disaster recovery is further complicated because persistent storage is untrusted and a malicious host may roll it back.

CCF offers strict serializability for committed read-write transactions and serializability for committed read-only transactions~\cite{Papadimitriou79}; committed transactions are always ordered by their identifiers.
However, a successful response from CCF is not itself evidence of commitment.
The leader executes a request and can return its result before replication completes, reducing the memory needed to retain pending responses.
Clients receive a transaction identifier, consisting of a term and sequence number (log index), and can query its status: \textsc{Pending}, \textsc{Committed}, or \textsc{Invalid}.
A pending transaction may commit or, if displaced following a change of leader, become invalid.
Clients can rely on the following status guarantee:
\begin{property}[Disjoint Commit and Invalid]\label{prop:disjoint-commit-invalid}
	No transaction will be reported as both \textup{\textsc{Committed}} and \textup{\textsc{Invalid}}.
\end{property}

These early responses still obey constraints: a pending transaction observes a prefix of committed transactions followed by a speculative sequence of pending transactions.
Leader changes can produce forks, but only one history can commit; speculative results must agree with that history if their transactions commit.
This behavior resembles fork-linearizability~\cite{mazieresBuildingSecureFile2002}, or fork sequential consistency for read-only transactions~\cite{Brandenburger17}.
Verification must therefore account for speculative responses and transaction status, rather than only histories of committed operations.

CCF applications access state through transactions over named key-value (KV) maps~\cite{CCFdocs}.
An endpoint invocation can read and write multiple maps atomically, observing a consistent view of the store and its own updates.
The framework uses optimistic concurrency control~\cite{Kung81}, detecting conflicts with concurrently executing transactions and automatically re-executing a transaction when necessary before applying its changes locally.
The resulting writes, rather than a re-execution of arbitrary application code, are replicated to other nodes.
Local application is distinct from global commitment: state derived from an uncommitted suffix may need to be rolled back when consensus selects a different history.
The key-value semantics must therefore preserve both atomic updates across maps and consistent reads as the replicated history advances or rolls back.
Some maps hold governance and consensus state that is fundamental to the correct operation of CCF.
Using the same transactional key-value store for both application and internal state connects application behavior, membership changes, and recovery, making the KV semantics important beyond the application interface.

\section{Modeling CCF in Lean}\label{sec:models}

Lean~\cite{Moura21} is a programming language and interactive theorem prover based on dependent type theory.
Proofs can be written directly as expressions or constructed interactively using \emph{tactics}, commands that transform proof goals into simpler subgoals.
Tactics support steps such as case analysis, induction, rewriting with equalities, and applying previously proved lemmas.
Automation searches for proofs, but the resulting proof terms are checked by Lean's small kernel.
External implementations of Lean's kernel are also available to independently recheck proofs.

We encode the intended system behavior as labeled state transition systems~\cite{Keller76} (\autoref{lst:trans}).
These models define the possible states of the system, the actions the system can take, the set of initial states, and the rules for taking steps from one state to another.
Each action is \emph{enabled} for a given state only if its preconditions are satisfied; for instance, a node will only send a heartbeat to all other nodes if it is currently a leader.
This is encoded in the optional state returned by the \texttt{next} function for each state and action.
Nondeterminism is made explicit by allowing multiple initial states and multiple enabled actions for any given state; for instance, a node might either receive a heartbeat or it might time out and begin an election.
The state transition system describes all possible valid executions of the model as a directed graph.
A model \emph{behavior} is a sequence of enabled actions starting from an initial state.
The \texttt{Reachable} predicate holds for any initial state and for any successor reached by an enabled action from a reachable state.
Properties of the system can then be stated in terms of reachable states and the behaviors leading to them.

\begin{leanlisting}[
	caption={State transition system (\texttt{STS}) in Lean.},
	label={lst:trans}
]
\begin{lstlisting}[float=tbp]
structure STS where
  State : Type
  Action : Type
  init : State → Prop
  next : State → Action → Option State

inductive Reachable
    (sys : STS) : sys.State → Prop
  | initial {s} : sys.init s → Reachable sys s
  | step {s t a} : Reachable sys s →
      sys.next s a = some t → Reachable sys t
\end{lstlisting}
\end{leanlisting}

\begin{leanlisting}[
	caption={An unsafe counter expressed as a state transition system in Lean (\autoref{lst:trans}).},
	label={lst:unsafe-counter}
]
\begin{lstlisting}[float=tb,linerange={3-4,6-45,48-51}]
inductive Phase where
  | idle | read | done

structure Thread where
  pc : Phase
  seen : Nat

structure State (n : Nat) where
  ctr : Nat
  ts : Fin n → Thread

inductive Action (n : Nat) where
  | read (t : Fin n) | write (t : Fin n)

def init {n : Nat} (s : State n) : Prop :=
  s.ctr = 0 ∧
    ∀ t, s.ts t = { pc := .idle, seen := 0 }

def next {n : Nat} (s : State n) :
    Action n → Option (State n)
  | .read t =>
    if (s.ts t).pc = .idle then
      some { s with ts := (fun i ↦
        if i = t then
          { pc := .read, seen := s.ctr }
        else s.ts i) }
    else none
  | .write t =>
    if (s.ts t).pc = .read then
      some
        { ctr := (s.ts t).seen + 1
          ts := fun i ↦
            if i = t then
              { s.ts i with pc := .done }
            else s.ts i }
    else none

def counter (n : Nat) : STS where
  State := State n
  Action := Action n
  init := init
  next := next

theorem no_lost_updates (n : Nat) :
    ∀ s, Reachable (counter n) s →
      (∀ t, (s.ts t).pc = .done) → s.ctr = n
\end{lstlisting}
\end{leanlisting}

\begin{figure}[tb]
    \centering
    \resizebox{\linewidth}{!}{\begin{tikzpicture}[
    y=0.78cm,
    state/.style={draw, rounded corners=2pt, minimum height=14pt, align=left,
        inner xsep=4pt, inner ysep=2pt, font=\scriptsize\ttfamily},
    lost/.style={very thick, draw=red!65!black, fill=red!18},
    action/.style={font=\scriptsize\ttfamily, inner xsep=4pt, inner ysep=1pt},
    transition/.style={-{Latex[length=4pt]}, semithick}
]
    \newcommand{\counterendpoint}[4]{%
        ctr = #1\\[1pt]
        \shortstack[l]{pc\textsubscript{A}=#2\\seen\textsubscript{A}=#3}%
        \hspace{4pt}%
        \shortstack[l]{pc\textsubscript{B}=#2\\seen\textsubscript{B}=#4}%
    }

    \node[state] (initial) at (0,0.05) {\counterendpoint{0}{idle}{0}{0}};
    \node[state] (read0) at (-1.42,-1.15) {ctr = 0};
    \node[state] (read1) at ( 1.42,-1.15) {ctr = 0};
    \node[state] (done0) at (-2.75,-2.30) {ctr = 1};
    \node[state] (bothRead) at (0,-2.30) {ctr = 0};
    \node[state] (done1) at ( 2.75,-2.30) {ctr = 1};
    \node[state] (fresh1) at (-2.75,-3.45) {ctr = 1};
    \node[state] (stale1) at (-0.92,-3.45) {ctr = 1};
    \node[state] (stale0) at ( 0.92,-3.45) {ctr = 1};
    \node[state] (fresh0) at ( 2.75,-3.45) {ctr = 1};
    \node[state] (serial01) at (-2.75,-4.65) {\counterendpoint{2}{done}{0}{1}};
    \node[state,lost] (lostUpdate) at (0,-4.65) {\counterendpoint{1}{done}{0}{0}};
    \node[state] (serial10) at ( 2.75,-4.65) {\counterendpoint{2}{done}{1}{0}};

    \draw[transition] (initial) -- node[action,left] {A read} (read0);
    \draw[transition] (initial) -- node[action,right] {B read} (read1);
    \draw[transition] (read0) -- node[action,left] {A write} (done0);
    \draw[transition] (read0) -- node[action,left] {B read} (bothRead);
    \draw[transition] (read1) -- node[action,right] {A read} (bothRead);
    \draw[transition] (read1) -- node[action,right] {B write} (done1);
    \draw[transition] (done0) -- node[action,right] {B read} (fresh1);
    \draw[transition] (bothRead) -- node[action,left] {A write} (stale1);
    \draw[transition] (bothRead) -- node[action,right] {B write} (stale0);
    \draw[transition] (done1) -- node[action,left] {A read} (fresh0);
    \draw[transition] (fresh1) -- node[action,left] {B write} (serial01);
    \draw[transition] (stale1) -- node[action,left] {B write} (lostUpdate);
    \draw[transition] (stale0) -- node[action,right] {A write} (lostUpdate);
    \draw[transition] (fresh0) -- node[action,right] {A write} (serial10);
\end{tikzpicture}}
    \caption{Reachable states of the unsafe counter with threads A and B.
		From one initial state, 12 further states are reachable through four actions.
        For brevity, thread-local state is shown only for the initial and terminal states.
        The highlighted terminal state loses an update.}\label{fig:unsafe-counter-two-threads}
\end{figure}
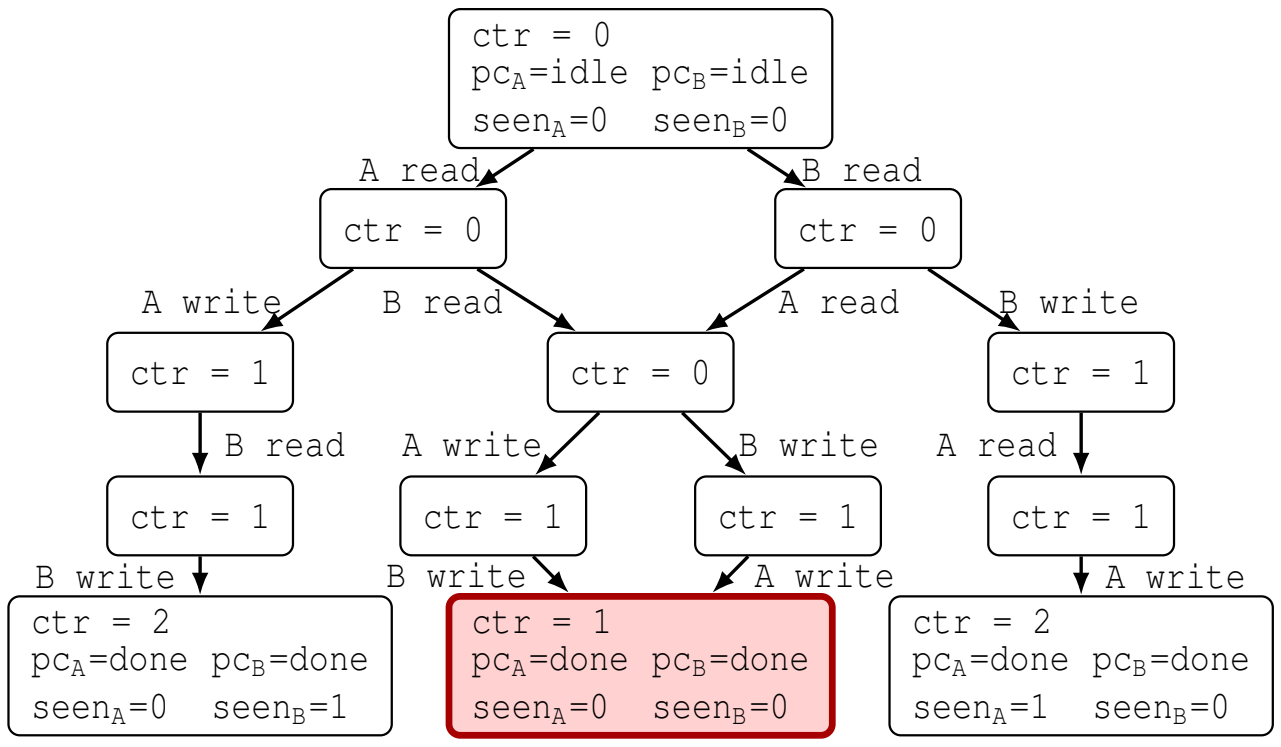

\autoref{lst:unsafe-counter} illustrates this abstraction with a simple shared counter.
Each of $n$ threads reads the counter \texttt{ctr} and later writes back its observed value plus one.
The thread's phase determines which action is enabled; disabled actions return \texttt{none}.
The proposed theorem \texttt{no\_lost\_updates} states that in every reachable state, if all $n$ threads have finished, the counter equals $n$.
\autoref{fig:unsafe-counter-two-threads} shows why the claim is false for two threads: if both read zero before either writes, both write one.

Some of our models use a multi-node transition system, in which the models describe the local behavior of each node, local actions such as handling timeouts, and actions for handling incoming messages.
This produces a state transition system where the state contains the local state of every node and the set of messages in transit between nodes, and actions consist of either a single local action or a message delivery between nodes.
Message delivery is unordered and, like all actions, is nondeterministic and thus not guaranteed to occur in any particular order or at all.

In the remainder of this section, we illustrate how we used our classic and multi-node state transition systems to formalize CCF's distributed architecture.
Our models and their associated properties were formulated iteratively by agents with feedback from the CCF engineering team.
In contrast, the proofs were developed solely by agents without human review; we depend on the Lean kernel to ensure their correctness.
Some of our models were influenced by our earlier formalizations in \tlaplus~\cite{Howard25}, and we have extended the scope of our verification beyond those models as the costs have continued to decrease.

\subsection{Consensus}\label{sec:consensus}

Our consensus model describes CCF's custom consensus protocol as a multi-node state transition system.
Each node tracks its role, term, log, commit index, replication progress, and voting state.
Local actions model steps such as appending transactions, sending log entries, handling timeouts, nominating successors, and initializing backups; message deliveries handle replication and elections, including pre-voting.
There is no modeled clock or fairness assumption.
Membership and retirement are derived from each node's own log, rather than from a single global configuration, so membership can change dynamically and nodes can temporarily disagree about the active membership.
A newly joined node can start with an empty log or it can be bootstrapped from a committed prefix ending at a signature.
Faithfully modeling the reconfiguration process significantly complicated the consensus model but was nonetheless necessary to accurately capture the behavior of CCF.

\autoref{lst:committed-logs} gives a simplified Lean statement of Commit Safety (\autoref{prop:smr}), stating that the committed logs of any two nodes, at any two states of a valid execution, are prefix-comparable.
Here \texttt{Behaviors} represents valid executions of the state transition system, and both states must belong to the same behavior.

\begin{leanlisting}[
	caption={Commit Safety in Lean.},
	label={lst:committed-logs}
]
\begin{lstlisting}[float=tbp,linerange={15-20}]
theorem commit_safety : ∀ (behavior : Behaviors),
  ∀ (a b : State) (s t : NodeState),
    a ∈ behavior ∧ b ∈ behavior ∧
    s ∈ a.nodes ∧ t ∈ b.nodes →
    isPrefix s.committed t.committed ∨
    isPrefix t.committed s.committed
\end{lstlisting}
\end{leanlisting}

We also prove that a successful step preserves each node's committed prefix, that two distinct nodes cannot be primary in the same term, and that every positive commit index points to a signature entry.
Deadlock freedom holds after bootstrapping, once a node has committed a signature; it does not imply eventual election or commitment.
Node-local proofs establish commit invariants, while a cross-node history invariant supports election safety and committed-log agreement.
These are theorems over the state transition system, not checks over a bounded collection of executions.
These properties are proved for all configurations admitted by the model, rather than only for particular cluster sizes or membership configurations.

\subsection{Disaster recovery}\label{sec:recovery}

Our disaster recovery model describes a decision protocol that automatically selects which recovered node opens the service and which nodes join it.
This protocol can be used in situations where nodes are restarted on at least a subset of the hardware that ran the previous network, and can therefore use TEE-based unsealing.
Each node is supplied with the last signed transaction identifier from its recovered log.
Its local state tracks gossip received from other nodes, votes, the chosen opener, and progress through gossiping, voting, opening, joining, and open phases.
Local actions model retries and timeouts, while message deliveries exchange gossip, votes, and opening announcements.
The multi-node transition system composes these local steps over an unordered message queue.
Quote and certificate validation are represented by acceptance or rejection outcomes, rather than by modeling the cryptography.

The principal safety property states that all quorum-opening notifications in a behavior originate from the same node.
We also prove conditional freshness guarantees: a quorum opener passes the consensus vote-freshness check against a strict majority of recovered logs if each voter has received its own gossip; a corresponding guarantee covers failover openings when every node has complete information about the recovered logs.
Freshness compares transaction views and sequence numbers, rather than establishing preservation of complete committed log prefixes.
Additional properties cover gossip freezing and rejection, quorum-opening and timeout-step behavior, and deadlock freedom.
The latter asserts that an action remains enabled, not that recovery eventually completes.

\subsection{Consistency}\label{sec:client}

Our Lean consistency model describes the externally visible behavior of a service running a simple append-and-read application.
It abstracts from individual nodes and protocol messages, retaining just an append-only client history and a collection of log branches, one per leader view.
Read-write transactions append a unique identifier and observe the preceding writes; read-only transactions observe a branch without modifying it.
This exposes transaction ordering by ensuring all read-write transactions conflict.

The model's actions generate requests, execute writes, return write or forwarded-read responses, report commitment or invalidation, append other log entries, and elect new leaders.
Write execution, initial response, and status reporting are separate steps, reflecting CCF's early response mechanism.
An election creates a branch by copying a prefix compatible with known commitments, while preserving older branches.
Writes and forwarded reads may still select a former leader's branch.
Commitment is tracked through received status reports, and guards prevent committed writes from observing writes already known to be invalid.

The main consistency guarantee combines two theorems.
Ordered-serializability states that committed write responses, ordered by transaction identifier, have strictly extending observations, with each later observation ending in its own write.
Ordered-real-time states that this order respects request-to-initial-response intervals: if one committed write's initial response precedes another's request, their identifiers have the same order.
The interval ends at the initial response, not at a later committed-status notification.
Supporting properties establish request/response matching, transaction identity, observation validity, and commitment/invalidation constraints.
For instance, \autoref{lst:committed-or-invalid} gives a simplified Lean statement of Disjoint Commit and Invalid (\autoref{prop:disjoint-commit-invalid}).
We also prove deadlock freedom and supply witness executions for the public properties.
The proofs quantify over valid executions of the Lean transition system; they do not require a fixed bound on history length or the number of leader views.

\begin{leanlisting}[
	caption={Disjoint Commit and Invalid in Lean.},
	label={lst:committed-or-invalid}
]
\begin{lstlisting}[float=tbp,linerange={12-16}]
theorem committed_or_invalid :
  ∀ (behavior : Behaviors),
  ∀ (state : State) (txid : TxID),
    state ∈ behavior ∧
    txid ∈ state.committed → txid ∉ state.invalid
\end{lstlisting}
\end{leanlisting}

\subsection{Key-value semantics}\label{sec:kv}

Our key-value model describes the observable behavior of CCF's transactional store, independently of consensus and application code.
Its state contains stores and live transaction attempts, including versioned map contents, pending writes, captured views, and transaction terms.
Actions model transaction creation, map acquisition, reads and writes, iteration, conflict checking, local application, compaction, and rollback.
Maps are acquired lazily: each acquisition pins a local view and a globally committed view for the remainder of the attempt.
The model distinguishes local application from global commitment and tracks map lineage so that reusing a version after rollback cannot revive a discarded transaction's authority to apply.

We prove read-your-writes and read-your-deletions, atomic publication across maps, and preservation of unrelated keys.
The serializability properties relate normal observations to a sequential reference: each live attempt's operations agree with its pinned data, and applications along a local branch admit application order as a serial witness.
While normal map views within a transaction cannot mix snapshots across a rollback, the model does not impose one permanent serial order across rollbacks or combine per-map globally committed reads into a single snapshot.
Further properties establish that captured map views remain fixed, rollback preserves the durable prefix and discards the suffix, and stale terms or discarded map lineage prevent application.
This model demonstrates that our state transition abstraction is useful for reasoning about concurrency as well as distributed protocols.

\section{Trace Validation}\label{sec:trace}

\begin{figure}[t]
	\centering
	\resizebox{\linewidth}{!}{%
		\begin{tikzpicture}[
				font=\small,
				stage/.style={draw, fill=gray!10, rounded corners=2pt, minimum width=2.1cm,
						minimum height=0.62cm, align=center},
				data/.style={font=\footnotesize, align=center},
				flow/.style={-Latex, semithick},
				reject/.style={-Latex, semithick, dashed},
				fail/.style={fill=white, inner sep=0.5pt, pos=0.45}
			]
			\node[stage] (impl) at (0,1.25) {Implementation};
			\node[stage] (collect) at (0,0) {Collection};
			\node[stage] (reduce) at (4.1,0) {Reduction};
			\node[stage] (replay) at (8.2,0) {Validation};
			\node[stage] (model) at (8.2,1.25) {Model};
			\node[data] (norule) at (4.1,-1.18) {an event fits\\no rule};
			\node[data] (mismatch) at (8.2,-1.18) {an action is disabled, or\\state or messages differ};

			\draw[flow] (impl) -- node[data, right] {events} (collect);
			\draw[flow] (collect) -- node[data, above] {trace} (reduce);
			\draw[flow] (reduce) -- node[data, above] {actions,\\observations} (replay);
			\draw[flow] (model) -- node[data, right] {\texttt{next}} (replay);
			\draw[reject] (reduce) -- node[fail] {$\times$} (norule);
			\draw[reject] (replay) -- node[fail] {$\times$} (mismatch);
		\end{tikzpicture}%
	}
	\caption{Trace validation pipeline.}\label{fig:trace-pipeline}
\end{figure}
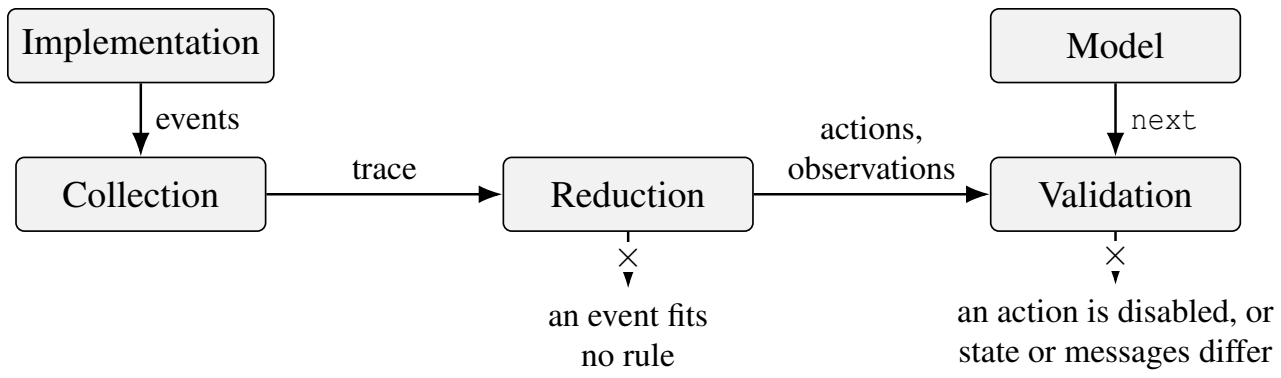

\begin{figure}[t]
	\centering
	\resizebox{\linewidth}{!}{%
		\begin{tikzpicture}[
				font=\footnotesize,
				ev/.style={draw, fill=gray!10, minimum width=4.6cm, minimum height=0.38cm,
						inner sep=1pt, font=\footnotesize\ttfamily},
				ins/.style={draw, rounded corners=2pt, minimum width=3.9cm, minimum height=0.38cm,
						inner sep=1pt},
				title/.style={font=\small},
				flow/.style={-Latex, semithick}
			]
			\node[title] at (0,0.92) {Trace events};
			\node[title] at (6.6,0.92) {Actions and observations};

			\node[anchor=west] at (-2.3,0.44) {\emph{A follower receives} \textsc{AppendEntries}};
			\node[ev] (a1) at (0,0) {recv\_append\_entries};
			\node[ev] (a2) at (0,-0.41) {execute\_append\_entries\_sync};
			\node[ev] (a3) at (0,-0.82) {commit};
			\node[ev] (a4) at (0,-1.23) {send\_append\_entries\_response};
			\node[ins] (ia1) at (6.6,-0.205) {observe the follower's state};
			\node[ins] (ia2) at (6.6,-0.615) {action: deliver the message};
			\node[ins] (ia3) at (6.6,-1.025) {observe the follower's sends};
			\draw[decorate, decoration={brace, amplitude=4pt}]
			([xshift=3pt]a1.north east) -- ([xshift=3pt]a4.south east);
			\draw[flow] (2.65,-0.615) -- (ia2.west);

			\node[anchor=west] at (-2.3,-1.84) {\emph{A leader's timer ticks}};
			\node[ev] (b1) at (0,-2.30) {tick};
			\node[ev] (b2) at (0,-2.71) {send\_append\_entries};
			\node[ev] (b3) at (0,-3.12) {send\_append\_entries};
			\node[ins] (ib1) at (6.6,-2.095) {observe the leader's state};
			\node[ins] (ib2) at (6.6,-2.505) {action: send to one follower};
			\node[ins] (ib3) at (6.6,-2.915) {action: send to another};
			\node[ins] (ib4) at (6.6,-3.325) {observe the leader's sends};
			\draw[decorate, decoration={brace, amplitude=4pt}]
			([xshift=3pt]b1.north east) -- ([xshift=3pt]b3.south east);
			\draw[flow] (2.65,-2.71) -- (4.65,-2.71);
		\end{tikzpicture}%
	}
	\caption{Reduction of two logical steps of the implementation into model actions and observations: several events can reduce to one action (top) or several (bottom).}\label{fig:trace-reduction}
\end{figure}
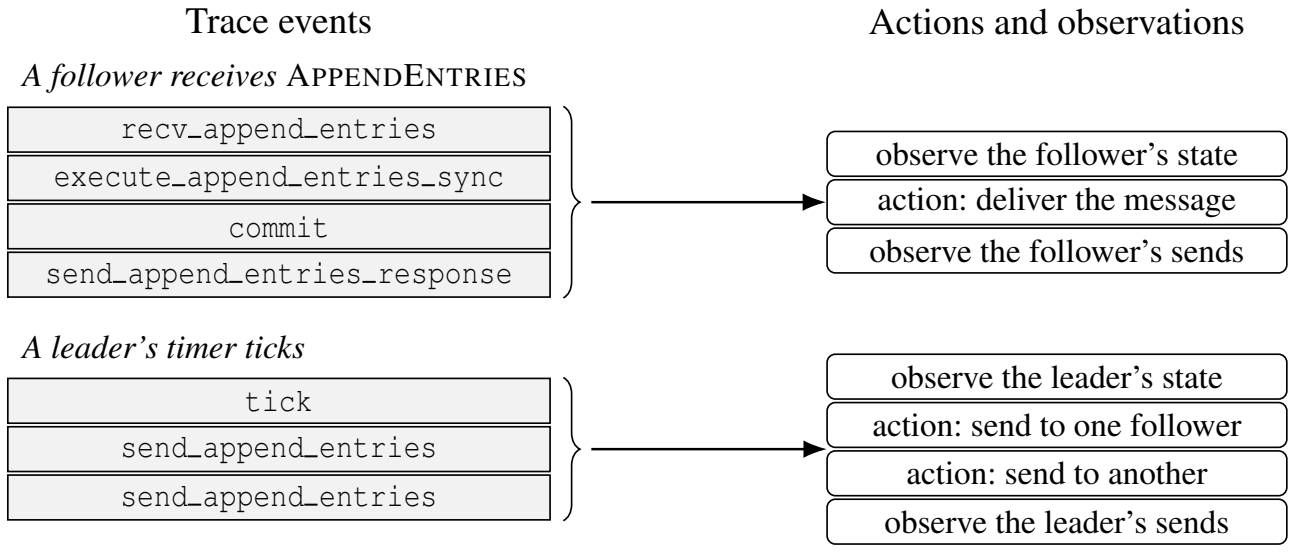

The theorems of \autoref{sec:models} only apply to our models, and therefore we need to ground these models in the implementation.
Trace validation is how we do that.

First, we use lightweight instrumentation to record a \emph{trace} of events from the implementation.
Then, we validate that trace by checking that for each implied step from the trace, the observed implementation state matches the model state.
If a trace passes, then the events and state it records are consistent with a model behavior; implementation state that is not recorded is not checked.
The larger and more varied the corpus of traces that validate, the more confidence we have that every implementation behavior is also a model behavior and the model is aligned with the implementation.

Rather than searching for a matching behavior as in our earlier verification efforts~\cite{Howard25}, we directly encode our understanding of what the corresponding model action \emph{should be} in a deterministic reduction function (\autoref{fig:trace-pipeline}).
The reduction maps a trace of events to the expected sequence of actions and observed states.
Here, we describe the pipeline for consensus; the other models use a similar pipeline. \autoref{tab:trace-models} summarizes the differences.
\begin{table}[t]
	\footnotesize
	\centering
	\setlength{\tabcolsep}{4pt}
	\caption{Trace validation of the four models.}\label{tab:trace-models}
	\begin{tabularx}{\linewidth}{@{}lY{1.05}Y{0.95}@{}}
		\toprule
		Model       & Traces from                                & Compared                             \\
		\midrule
		Consensus   & scenario driver, end-to-end tests          & node state, message headers          \\
		DR          & unit scenarios, end-to-end recovery tests  & protocol phase, messages             \\
		Consistency & dedicated client test, end-to-end tests    & transaction identifiers and statuses \\
		KV store    & instrumented unit tests, concurrent fuzzer & operation results                    \\
		\bottomrule
	\end{tabularx}
\end{table}
Improving on the coverage of our previous approach~\cite{Howard25}, which validated traces from a scripted driver alone, we now extend trace collection with traces from CCF's end-to-end test suite.
The driver runs several nodes in one thread, with the clock and network driven by the specified scenarios, which cover elections, reconfiguration, node retirement, and network faults that seldom arise naturally.
The end-to-end tests run complete nodes as separate processes, with real timing and networking; however, the nodes of a test share a machine's clock.
Tracing end-to-end tests has allowed us to discover a synchronization bug in CCF.
Because the traces are captured afresh whenever CCF changes, they also act as regression tests: a change whose traced behavior steps outside the model fails validation.

\textbf{Trace collection.}
The implementation emits events through a custom tracing layer, so that tracing can run in production with marginal overhead.
Each consensus event carries a snapshot of the node's relevant consensus state, such as the term, role, and log and commit indices, or message details; information that is irrelevant to the consensus model, such as the content of application transactions, is omitted.

\textbf{Trace reduction.}
A \emph{reduction} encodes our understanding of how a trace of implementation events should map to a model behavior.
It groups events from the trace into logical actions of the implementation and, in doing so, reduces a stream of trace events into a stream of model actions and observations~(\autoref{fig:trace-reduction}).
The actions encode the expected model behavior, while the observations validate that the event state matches the model.

\textbf{Trace validation.}
During validation, the actions are applied using the model's \texttt{next} function (\autoref{lst:trans}), with validation failing if the action is not enabled.
Similarly, validation checks observations, typically by comparing the snapshot in the first event of a step with the model's corresponding state, such as a node's term and commit index.
An accepted trace's reduction therefore forms, by construction, a finite execution of the verified model in which the actions and observations match the implementation events.

\textbf{Debugging trace validation.}
When a trace does not validate, this shows that the specific set of actions and observations does not explain the trace, not that none can.
Trace validation can benignly fail when changing the traced events, or changing control flow, as this will change the required reduction rules.
However, debugging such a failure is straightforward as the author of the change, or their agent, can directly check that the reduced actions match the expectation for the implementation events.
If they do not match, then there is a bug in the reduction; otherwise, there is a bug in the implementation or model.
In both cases, the author already has a regression trace to guide resolution.

\begin{table*}[t]
	\footnotesize
	\centering
	\setlength{\tabcolsep}{4pt}
	\caption{Specified properties of the four Lean models.}\label{tab:lean_properties}
	\begin{tabularx}{\linewidth}{@{}lrY{1}r@{}}
		\toprule
		Model & Properties & Property overview & LoC \\
		\midrule
		Consensus & 5 & Committed-log agreement and growth; election safety, commit signatures, and post-bootstrap deadlock freedom. & 125 \\
		DR & 8 & Unique quorum opener, conditional log freshness, gossip freezing/rejection, quorum/timeout steps, and deadlock freedom. & 163 \\
		Consistency & 18 & Committed-write serializability and real-time order; request/response matching, identity, observations, commitment/invalidation, and deadlock freedom. & 342 \\
		KV store & 38 & Read-your-writes, atomic publication, normal-view branch serializability, pinned views, rollback safety, stale-term/discarded-lineage rejection, and deadlock freedom (allowing stutter). & 520 \\
		\midrule
		Total & 69 &  & 1,150 \\
		\bottomrule
	\end{tabularx}
\end{table*}

\begin{table*}[t]
	\footnotesize
	\centering
	\setlength{\tabcolsep}{4pt}
	\caption{Scale and scope of the four Lean models.}\label{tab:lean_models}
	\begin{tabularx}{\linewidth}{@{}lrrrY{1}cr@{}}
		\toprule
		Model & \shortstack[r]{Action\\Types} & \shortstack[r]{Msg.\\Types} & Vars & Model overview & Multi-node & LoC \\
		\midrule
		Consensus & 12 & 7 & 13 & Raft elections/pre-voting, replication, dynamic membership, backup initialization, and retirement. & $\checkmark$ & 817 \\
		DR & 5 & 3 & 9 & Gossip, voting, retries, timeouts, failover, and service reopening. & $\checkmark$ & 260 \\
		Consistency & 8 & --- & 3 & Client histories, forwarded reads/writes, commitment, invalidation, and leader changes. & $\times$ & 200 \\
		KV store & 13 & --- & 2 & Transactions, optimistic concurrency control, local/global views, iteration, compaction, and rollback. & $\times$ & 472 \\
		\midrule
		Total & 38 & 10 & 27 &  &  & 1,749 \\
		\bottomrule
	\end{tabularx}
\end{table*}

\section{Results}\label{sec:results}

To begin, we summarize the scope of the properties, models, and proofs for our Lean specifications.
All 69 properties in \autoref{tab:lean_properties} have a corresponding witness that shows that premises can hold or, for premise-free claims, that the conclusions have nontrivial effects.
For the multi-node models in \autoref{tab:lean_models}, the action-type count includes each local action and one delivery action per message type.
The variable count for each multi-node model includes the state fields of one node plus one shared message queue.
In \autoref{tab:lean_proofs}, Thm/Def reports counts of auxiliary theorems and definitions, respectively.
The Time column reports Lean kernel checking time in seconds for each package, including both kinds of proof, as reported by the CCF CI.
We have also separately validated our proofs with three external Lean kernels (con-leche~\cite{ConLeche}, con-ron~\cite{ConRon}, and Nanoda~\cite{Nanoda}).
See \experimentaldetails{} for further details on our methodology.

\begin{table}[b]
	\footnotesize
	\centering
	\setlength{\tabcolsep}{1pt}
	\caption{Scale and supporting declarations of the Lean proofs.}\label{tab:lean_proofs}
	\begin{tabular*}{\linewidth}{@{\extracolsep{\fill}}lrrrrr@{}}
		\toprule
		& \multicolumn{2}{c}{Property proofs} & \multicolumn{2}{c}{Witness proofs} & \\
		\cmidrule(lr){2-3}\cmidrule(lr){4-5}
		Model & LoC & Thm/Def & LoC & Thm/Def & Time (s) \\
		\midrule
		Consensus & 9,791 & 508 / 89 & 852 & 48 / 15 & 87.1 \\
		DR & 5,011 & 144 / 55 & 1,048 & 41 / 11 & 73.9 \\
		Consistency & 3,812 & 106 / 26 & 476 & 5 / 0 & 80.3 \\
		KV store & 1,933 & 115 / 8 & 553 & 6 / 12 & 84.0 \\
		\midrule
		Total & 20,547 & 873 / 178 & 2,929 & 100 / 38 & 325.3 \\
		\bottomrule
	\end{tabular*}
\end{table}

\subsection{Proof regeneration and repair}\label{subsec:proof_cost}

CCF's models and their proofs were iteratively developed over more than four months, with different team members using different models, configurations, and workflows.
As a result, we cannot quote an accurate figure for the cost of this process.
However, we can design synthetic experiments to measure the cost of each iteration.
Each iteration can be categorized as either proving the model from scratch, finding a counterexample for an incorrect model, or repairing the proof after incremental improvements to the model or properties.

Each experiment passes if \texttt{lake check} accepts its changes in a clean checkout: Lean's kernel rechecks every proof, and unfinished proofs and non-standard axioms are rejected.
Although the model has access to the internet, we audit the transcript after each experiment to ensure that the agent does not cheat, and do not believe the proofs are in GPT-6.2 Sol's training data because the model's knowledge cutoff of June 1, 2026~\cite{openai-gpt-6-2-sol} predates their availability in CCF's open-source repository.
We use \texttt{xhigh} reasoning and GitHub Copilot CLI's autopilot mode~\cite{github-copilot-cli}, with explicit retries when content filtering occurred.
All runs completed, with none cheating; see \experimentaldetails{} for the execution environment and prompts.

\autoref{fig:proof-cost} reports the median of five runs per task, all of which passed.
In these tests, our most complex model, consensus, took a median of 126 minutes for generating the proof and cost \$23, while finding a counterexample took 16 minutes and \$1.
Repairing the consensus proofs after an incremental change took a median of 20 minutes and \$3.

\definecolor{proofgen}{HTML}{1B7837}
\definecolor{proofcx}{HTML}{D62728}
\definecolor{proofrepair}{HTML}{0072B2}
\DeclareRobustCommand{\proofgenmarker}{\tikz[baseline=0pt]{\draw[proofgen, line width=0.85pt] (0,2.3pt) circle (2.1pt);}}
\DeclareRobustCommand{\proofcxmarker}{\tikz[baseline=0pt]{\draw[proofcx, line width=0.85pt] (-1.8pt,0.5pt) -- (1.8pt,4.1pt) (-1.8pt,4.1pt) -- (1.8pt,0.5pt);}}
\DeclareRobustCommand{\proofrepairmarker}{\tikz[baseline=0pt]{\draw[proofrepair, line width=0.85pt] (0,4.4pt) -- (-2.2pt,0.4pt) -- (2.2pt,0.4pt) -- cycle;}}

\begin{figure*}[t]
	\centering
	\includegraphics[width=\linewidth]{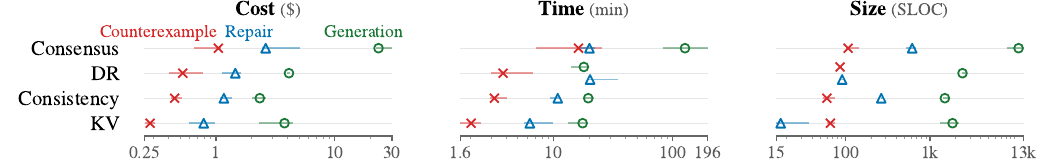}
	\caption{The cost in dollars, time in minutes, and lines of Lean for each task: generating a proof from scratch (\proofgenmarker), finding a counterexample to an incorrect model or property (\proofcxmarker), and repairing a proof after model changes (\proofrepairmarker). Markers show the median of five runs and bars the range, on logarithmic axes.}\label{fig:proof-cost}
\end{figure*}

\textbf{Proof generation.}
To test this, we take a checkout of CCF's main branch (without Git history), delete the model's proof directory, including all invariants and lemmas, leaving only the model and the property theorems, and ask the agent to prove the properties.
For DR, consistency, and the KV store, the proofs are largely mechanical.
Consensus is slower and more expensive, because the agent must find an inductive invariant.
Committed-log agreement and election safety do not follow from single-node guarantees; in CCF they rest on a cross-node history invariant with 20 clauses~\cite{CCF-SafetyInvariant}.
Although some of its clauses are bookkeeping, such as a node's term never decreasing, the difficulty lies in the clauses that tie commits to later elections under reconfiguration.
In pilot experiments, older models and lower effort levels often gave up before finding the invariant.

\textbf{Counterexample finding.}
We use the same setup as for generation; however, for each model we also reintroduce a bug from \autoref{subsec:lean_bugs} into the model or property: follower overcommit in consensus, a dropped premise from the quorum-opening property in DR (where no model bug was available), the flawed ordered-serializability property in consistency, and the missed read conflict in the KV store.
We also extend the prompt to ask for a proof or a concrete counterexample.
In all cases, finding a counterexample is roughly an order of magnitude cheaper than proving the model, though only a proof establishes that no counterexamples remain.

\textbf{Proof repair.}
To back-test proof repair, we chose one recent change that broke the existing proofs without changing the theorem statements.
For consensus, we allowed a follower to join from a snapshot (\href{https://github.com/microsoft/CCF/pull/8720}{\#8720}); for DR, we generalized the model to let any subset of the nodes take part rather than restricting participation to a fixed set (\href{https://github.com/microsoft/CCF/pull/8600}{\#8600}); for consistency, we loosened a constraint on the ordering of elections that disallowed some valid elections (\href{https://github.com/microsoft/CCF/pull/8693}{\#8693}); and for the KV store, we allowed staged writes and scans to be unordered rather than list-ordered (\href{https://github.com/microsoft/CCF/pull/8831}{\#8831}).
For each change, we take its historical merge revision, restore the relevant proofs from before the change, and ask the agent to repair them against the updated model.

\subsection{Bugs found}\label{subsec:lean_bugs}

\autoref{tab:lean_bugs} lists implementation bugs uncovered while developing the Lean models, constructing proofs, or testing the C++ implementation against the models, excluding our prior findings~\cite{Howard25}.

\begin{table}[t]
	\footnotesize
	\centering
	\setlength{\tabcolsep}{2pt}
	\caption{CCF implementation bugs found during Lean verification.}\label{tab:lean_bugs}
	\begin{tabularx}{\linewidth}{@{}Y{1.30}Y{0.70}l@{}}
		\toprule
		Bug & Effect & Model \\
		\midrule
		Unsynchronized rollback~[\href{https://github.com/microsoft/CCF/pull/8921}{\#8921}] & Divergent follower ledger & Consensus \\
		Stale peers after rollback~[\href{https://github.com/microsoft/CCF/pull/8824}{\#8824}] & Obsolete successor candidates & Consensus \\
		Commit blocked by reconfiguration~[\href{https://github.com/microsoft/CCF/pull/8728}{\#8728}] & Unnecessary quorum wait & Consensus \\
		Skipped commit check~[\href{https://github.com/microsoft/CCF/issues/8606\#issuecomment-6857811665}{\#8606}] & Earlier entry stalls & Consensus \\
		Follower overcommit~[\href{https://github.com/microsoft/CCF/pull/8172}{\#8172}] & Divergent committed logs & Consensus \\
		Mixed KV view after rollback~[\href{https://github.com/microsoft/CCF/pull/8799}{\#8799},~\href{https://github.com/microsoft/CCF/pull/8795}{\#8795}] & No consistent snapshot & KV store \\
		Missed KV read conflict~[\href{https://github.com/microsoft/CCF/pull/8320}{\#8320},~\href{https://github.com/microsoft/CCF/pull/8339}{\#8339}] & Stale read dependency & KV store \\
		\bottomrule
	\end{tabularx}
\end{table}

\textbf{Unsynchronized rollback.}
When a leader is demoted to follower, it must roll back any in-flight transactions before adding any new ones.
However, the demotion and receive handler for a new \textsc{AppendEntries} were not synchronized, so with multiple threads this could lead to a diverged local ledger.
Hence our single-threaded scenario driver could not catch it, and it was exposed only after expanding trace validation to end-to-end tests.
The fix was simply adding a lock for synchronization, and centralizing rollback during demotion.

\textbf{Stale peers after rollback.}
Validation of generated consensus scenarios confirmed that a node could retain a peer introduced only by a discarded configuration.
The stale peer did not count toward a quorum, but could still receive replication messages or be nominated as a successor.
The fix removes peers that belong only to rolled-back configurations.

\textbf{Commit blocked by reconfiguration.}
Validation of some end-to-end consensus traces initially failed, with the model committing some transactions earlier than the implementation.
Upon closer inspection, the encoding of the commit rule in the implementation meant it would wait for votes from a new configuration when committing a signature \emph{before} that configuration.
This rule was conservative rather than unsafe, but could leave transactions pending indefinitely.
We therefore aligned CCF with the model's already-proved commit rule.

\textbf{Skipped commit check.}
In a single-node configuration, the leader can commit without waiting for other nodes.
However, if a batch of transactions included adding another node, then the leader would skip the commit check for that batch until it heard back from the other node.
This was also found via trace validation, and the fix is to skip the commit check when there are other nodes \emph{before} a batch is applied.

\textbf{Follower overcommit.}
Attempting to prove Commit Safety in Lean exposed that when a follower received an \textsc{AppendEntries} with a commit index past the enclosed entries, it would advance its commit index past the received portion of the ledger, bypassing verification and committing different entries at the same index as the rest of the cluster.
The fix limits follower commitment to the verified portion of the log.
We reproduced the issue in our scenarios, which showed that our earlier \tlaplus{} model captured the same bug, but triggering it requires roughly 50 actions (multiple elections, divergent log suffixes, and a delayed negative acknowledgment); neither exhaustive checking nor simulation reached that state.

\textbf{Mixed KV view after rollback.}
Reviewing the KV model exposed a gap between per-map guarantees and a transaction-wide snapshot.
A read-only transaction could retain one map view from before a rollback, acquire another afterward, and complete successfully even though no snapshot contained both views.
The existing trace validator accepted the trace because the model also allowed it.
A Lean counterexample demonstrated the violation of the stronger property, and the C++ fix rejects new map acquisitions after a rollback.

\textbf{Missed KV read conflict.}
The concurrent fuzzer built for KV trace validation exposed a conflict that ordinary commit checks missed.
CCF used zero both for ``no whole-map read'' and for a read of an existing empty map at revision zero.
This allowed a read-dependent transaction to publish its writes even after another transaction had changed the map it read.
The fix distinguishes an absent dependency from a dependency at revision zero.

\textbf{Specification bugs.}
Verification also uncovered two errors in the properties of our earlier \tlaplus{} consistency model, rather than in CCF itself.
The ordered serializability invariant assumed that consecutive responses in the history filtered to transactions with an observed committed status corresponded to consecutive writes in the log.
An intervening write could be visible to the later transaction without having a recorded response or status of its own.
The multi-node CI check bounded histories to six client events; the shortest counterexample required seven events (ten model transitions).
The repaired invariant allows the later observation to extend the earlier one by more than one write, provided it ends with the later transaction's own write~(\href{https://github.com/microsoft/CCF/pull/8134}{\#8134}).

While investigating that counterexample, we found that the real-time ordering invariant looked for a read-write request's matching response among read-only responses~(\href{https://github.com/microsoft/CCF/pull/8138}{\#8138}).
No such response could match the request, so the implication was vacuously true regardless of the history bound.
Both sets contained ordinary history indices; a typed lookup requiring a read-write response index could have rejected the mix-up.
A witness satisfying the premises of the intended check would also have exposed the error: no such witness exists for the original premise.

\subsection{Trace validation coverage and effectiveness}\label{subsec:trace_results}

As a lightweight measure of the thoroughness of the trace validation of our implementation, we can use code coverage metrics over the relevant portion of the C++ implementation.
First, we map each Lean specification to its corresponding set of C++ implementation files, 26 in total across all four specifications.
Then, we use \emph{implementation masks} to isolate relevant protocol code from unmodeled plumbing such as tracing, transport, persistence framing, cryptography, and scheduling---leaving 6,456 LoC out of 9,968 total across those files.

\begin{table}[t]
	\footnotesize
	\centering
	\setlength{\tabcolsep}{2pt}
	\caption{Comparison of the line and branch coverage of CCF's full CI suite (Total) against the subset that we have trace-validated (Trace-validated).}\label{tab:trace_coverage}
	\begin{tabular*}{\linewidth}{@{\extracolsep{\fill}}lrrrr@{}}
		\toprule
		& \multicolumn{2}{c}{Total} & \multicolumn{2}{c}{Trace-validated} \\
		\cmidrule(lr){2-3}\cmidrule(lr){4-5}
		Model & Line & Branch & Line & Branch \\
		\midrule
		Consensus & 97\% & 95\% & 88\% & 88\% \\
		DR & 98\% & 96\% & 85\% & 77\% \\
		Consistency & 97\% & 97\% & 79\% & 81\% \\
		KV store & 98\% & 97\% & 79\% & 73\% \\
		\midrule
		Total & 98\% & 96\% & 84\% & 81\% \\
		\bottomrule
	\end{tabular*}
\end{table}

\autoref{tab:trace_coverage} compares the code coverage over CCF's full CI suite against only the tests where we check trace validation.
The trace-validated subset covers 84\% of lines and 81\% of branches, while, in total, the full suite covers 98\% of lines and 96\% of branches.
The remaining gaps are mostly unreachable assertions and abort paths.

The trace-validated figures reflect the behaviors exercised by each model's current trace corpus rather than an intrinsic ceiling of trace validation, and rise as more tests are traced:
Consensus (88\% line / 88\% branch) combines 69 fault-injecting driver scenarios with 144 end-to-end cluster traces;
DR (85\% / 77\%) validates 3 unit scenarios and 3 SEV-SNP recovery traces, leaving defensive subsystem and KV-corruption guards to untraced unit tests;
Consistency (79\% / 81\%) validates 1 dedicated trace and 80 end-to-end traces across eight suites (including partition tests), while fault-injected consensus and forwarder errors are currently exercised only by untraced unit tests;
and KV store (79\% / 73\%) validates 8 unit-test cases and 8 concurrent fuzzer seeds, without yet tracing intra-function consensus, snapshot, history, and hook paths exercised elsewhere in CI.

This shows that the trace-validated tests exercise the bulk of the relevant C++ implementation.
Although line and branch coverage cannot rule out hidden behavioral differences, untested interleavings, or bugs in unexercised branches, it demonstrates that validation is not restricted to a narrow subset of the code and highlights gaps in the trace corpus.

\autoref{tab:trace_cost} reports the CI cost of validating this corpus (see \experimentaldetails{}).
Each Lean trace validator builds from scratch in 3.6--13.2~s (33.4~s total) and is cached across runs.
Validating all 316 traces (198,389 steps) takes 14.5~s of wall-clock time, dominated by the 144 end-to-end consensus traces (9.4~s across runner cores), with every other suite finishing in up to 2.5~s.
End to end, the follow-up job that validates end-to-end consensus, consistency, and DR traces adds 44~s when warm (Lean setup and trace validator builds are cached) and 72~s when cold.

\begin{table}[t]
	\footnotesize
	\centering
	\setlength{\tabcolsep}{2pt}
	\caption{Trace validation costs per model in CCF CI. Build is the time for an uncached \texttt{lake build} of the Lean trace validator; Validation is wall-clock validation time; totals sum unrounded measurements. \textsuperscript{a}Includes test linking, capture, and schema check.}\label{tab:trace_cost}
	\begin{tabular*}{\linewidth}{@{\extracolsep{\fill}}lrrrr@{}}
		\toprule
		Model & Traces & Steps & Build (s) & Validation (s) \\
		\midrule
		Consensus & 213 & 152,099 & 13.2 & 12.0 \\
		\quad\textit{scenarios} & 69 & 6,448 & --- & 2.5 \\
		\quad\textit{end-to-end} & 144 & 145,651 & --- & 9.4 \\
		DR & 6 & 530 & 6.4 & 1.2 \\
		\quad\textit{unit scenarios}\textsuperscript{a} & 3 & 68 & --- & 1.1 \\
		\quad\textit{end-to-end} & 3 & 462 & --- & 0.1 \\
		Consistency & 81 & 16,540 & 3.6 & 1.0 \\
		\quad\textit{dedicated} & 1 & 156 & --- & 0.1 \\
		\quad\textit{end-to-end} & 80 & 16,384 & --- & 0.8 \\
		KV store & 16 & 29,220 & 10.2 & 0.3 \\
		\quad\textit{unit tests} & 8 & 1,078 & --- & $<$0.1 \\
		\quad\textit{fuzzer} & 8 & 28,142 & --- & 0.3 \\
		\midrule
		Total & 316 & 198,389 & 33.4 & 14.5 \\
		\bottomrule
	\end{tabular*}
\end{table}

\section{Lessons Learned}\label{sec:lessons}

\textbf{Agentic proofs can scale to CCF's distributed protocols.}
Our experience shows that agent-constructed proofs need not be limited to small examples or protocols designed for verification.
We have applied them to models of CCF's key distributed and concurrent protocols, retaining details such as dynamic membership, node retirement, and rollback.
The resulting artifacts support CCF without requiring us to make substantial changes to the production implementation.
Instead, we prove properties of formalized models and use trace validation to continuously check their alignment with implementation executions.
The ease with which agents can construct proofs allows us to continuously refine and extend our models to capture more details of CCF's behavior.
This scalability is vital. For instance, efforts to prove consensus protocols typically omit reconfiguration due to its complexity; however, we were able to include it with relative ease and found that three of the five consensus bugs involved reconfiguration (\autoref{subsec:lean_bugs}).

The important division of responsibility is between constructing a proof and deciding what should be proved.
Agents can construct the supporting invariants, lemmas, and proof terms; Lean's kernel checks the resulting terms independently of how they were produced.
Humans still need to review the model, the property statements, and their assumptions.
A checked proof of the wrong specification provides little assurance about the intended system.
Likewise, proofs about a model do not establish correctness of the implementation: trace validation supplies evidence of alignment, not a complete proof of refinement.

In our experience, today's agents are already capable of constructing complex proofs for useful distributed system properties without assistance from formal verification experts.
Moreover, this effort did not require specially tuned models or custom harnesses; commercially available models, general-purpose coding agents, and simple prompts were sufficient for our needs.

\textbf{Agentic specifications in Lean require frameworks and guardrails.}
Lean is an expressive programming language and proof assistant, but it does not prescribe how to specify a distributed system.
Without a common structure, it is easy to mix protocol behavior, environmental assumptions, and trace-processing details in ways that obscure what a theorem guarantees.
Our state transition system interface provides that structure: explicit initial states, labeled actions, and a transition function that rejects disabled actions.
For multi-node protocols, a shared, reusable composition separates local node behavior from message delivery.
This makes choices such as unordered delivery and the absence of timing assumptions visible, rather than leaving them implicit in proof code.

The same discipline is needed at the boundary between specification and validation.
The proofs and trace validation must use the same transition function; trace validation must not become a separate, more permissive description of the protocol.
Witnesses provide a further guardrail by establishing satisfiable premises or nontrivial effects for the exported properties.
These conventions make agent-generated developments easier to review, while keeping the meaning of the verification under human control.
Human review remains essential when discrepancies arise: when an agent first spotted the mixed KV view after rollback (\autoref{subsec:lean_bugs}) as a mismatch between our specification, code, and documentation, it attempted to weaken the documented guarantees rather than fix the bug.

\textbf{Proofs replace model checking in our workflow.}
Our original choice of model checking traded compute time for accessibility: enumerating a bounded specification was more practical than constructing proofs by hand.
Agentic proof construction changes that trade-off.
In our experience, generating proofs and repairing them as the models evolve has become practical enough that we no longer have a use case for model checking in this verification workflow.
Once constructed, the proofs cover all executions admitted by their statements, without selecting finite exploration bounds.
Checking each model's properties and witnesses takes less than two minutes in the measured CI jobs (\autoref{tab:lean_proofs}).

This also removes the need to engineer our models primarily to control state-space explosion.
We can choose an abstraction that supports understandable specifications and meaningful trace validation, rather than one constrained by the cost of exhaustive exploration.
Moreover, moving to Lean brings benefits beyond replacing model checking: its static type system catches specification mistakes early and could have prevented the vacuously true real-time ordering property found in our earlier \tlaplus{} specification (\autoref{subsec:lean_bugs}).

\section{Related Work}\label{sec:related}

Formal verification of distributed systems provides the strongest guarantees of correctness, but has traditionally required substantial development effort and expertise.
For example, IronFleet~\cite{Hawblitzel17}, Verdi~\cite{Wilcox15}, PGo~\cite{hackettCompilingDistributedSystem2023}, Verus~\cite{Lattuada24Verus}, and Tulip~\cite{Chang26Tulip} provide machine-checked correctness guarantees for distributed systems.
Building on Verdi, Woos et al.~\cite{Woos16Raft} proved Raft's state-machine safety and developed techniques for structuring proofs to withstand changes to the protocol and its invariants.
These approaches remain difficult to apply to existing systems written in general-purpose languages.

Testing approaches (\emph{casual verification})~\cite{jepsen,Brooker20,Meng23} typically orchestrate clusters, schedule workloads, and inject faults such as partitions, crashes, and clock skew.
As systems grow, maintaining determinism becomes harder, runtimes increase, and spurious failures become more common.

More pragmatic verification efforts are not limited to smart casual verification; Amazon's S3 ShardStore service was augmented with \emph{lightweight verification}~\cite{bornholt21} using reference models written in Rust.
These models are simplified instantiations of program components that can be used to track program state under different input conditions.
Joshi et al.~\cite{Fernando26S3Express} extended this approach using instrumented serializability checks and long-running canaries against executable reference models.
Similarly, Jaber et al.~\cite{Jaber26S3Models} combine high-fidelity reference models with abstraction for continuous CI/CD model-based testing of the S3 API.
As in our work on CCF, the primary goals are usability and the ability to ensure correctness as both the implementation and the specification evolve over time.
These efforts check the executions they explore, whereas our Lean proofs establish properties of the models independently of which executions we test.

The verification landscape has changed rapidly with the advent of AI agents capable of constructing machine-checked proofs.
Concurrently with our work, TLAPS-Bench~\cite{Cheng26TLAPSBench} demonstrated agent-assisted proofs using the \tlaplus{} Proof System (TLAPS), including a proof of one of the two safety properties from our \tlaplus{} consensus specification~\cite{Howard25}.
Specifically, agents proved that committed logs are append-only, while agreement between committed logs remained unproved in their evaluation.
I3DP~\cite{Cao26I3DP} combines LLM-suggested invariant clauses with symbolic search over finite \tlaplus{} instances; its authors use TLAPS to establish safety for the unbounded protocols, including a model of MongoDB's Raft-based reconfiguration~\cite{Schultz22}.
In contrast, we use agents to construct and repair Lean proofs directly rather than embedding them in a dedicated invariant-synthesis procedure.

After some experimentation, we chose not to adopt Veil~\cite{Pirlea25Veil}, whose multimodal approach combines theorem proving and model checking in Lean, because we found that formal proofs provided all the guarantees we needed and that agents could construct counterexamples without explicit model-checking infrastructure.
Veil also provides a DSL for specifying distributed protocols as state transition systems; however, we opted to use Lean directly to avoid trusting an additional component, to fully leverage the existing Lean tooling, and to simplify the learning curve for anyone consuming our formalization.
These are the same reasons we previously opted to use \tlaplus{} directly~\cite{Howard25} instead of PlusCal~\cite{Lamport09PlusCal}.

Antithesis~\cite{Padhye26VerifyingFormalModels} recently used agents to generate \tlaplus{} specifications for two Raft implementations and validated the resulting models against implementation traces.
Like us, they observed that model checking only reached a limited subset of the state space, so they used agents to translate the \tlaplus{} specifications to Veil and then proved safety properties in Lean before validating the resulting proofs in TLAPS.
The authors note that they left out some practical aspects of the protocol, such as reconfiguration, to keep the model tractable.
We hypothesize that using one tool (Lean) instead of four (\tlaplus{}, Veil, Lean, and TLAPS) will make it quicker and easier for engineers and their agents to update the formalization as the implementation evolves.

Lean projects have used agents to prove properties of both production code and distributed protocols.
Ho et al.~\cite{Ho26AeneasRustLean} use Aeneas~\cite{Ho22Aeneas} to extract Lean models from SymCrypt's Rust code and agents to construct correctness proofs for those models.
Amazon reports an LLM-assisted Lean proof for Aurora's segment repair protocol~\cite{Cook26AmazonLean}.
Vero~\cite{Ye26Vero} benchmarks agents on proof generation and joint code-and-proof generation across multi-module Lean repositories derived from existing projects.
DeepMind's AlphaProof~\cite{Kohli26AlphaProofCode} uses agents to construct Lean proofs that compiled components of Signal's cryptographic protocol satisfy selected security properties.
Anthropic and Theorem~\cite{Lucas26FormalVerification} generated Rocq~\cite{rocq} proofs of crash freedom for 239 fuzz-test entry points across 123 open-source libraries, for bounded inputs under a model of single-threaded RISC-V Linux execution.
For CCF, we prove properties of protocol models written directly in Lean and use trace validation to check whether the models admit the observed behavior of the implementation.
We view this approach both as complementary to full verification, since trace validation has the potential to catch real-world deviations between the actual and assumed deployments, and as a lightweight stepping stone toward more comprehensive verification; for instance, we are currently exploring using Aeneas to prove our key-value store~\cite{ccf-rust-kv-verification}.
\section{Conclusion}\label{sec:conclusion}

This paper details our journey with smart casual verification of the distributed protocols in CCF using Lean Mean Tracing Machines.
Our experience demonstrates that agents can use Lean in an industrial setting to verify extensive and nuanced distributed protocols and that the verification process can be integrated into the development workflow of an evolving production codebase.

\bibliographystyle{plainurl}
\bibliography{refs}

\begin{thebibliography}{10}

\bibitem{SEV-SNP}
AMD.
\newblock {AMD} {SEV}-{SNP}: Strengthening {VM} isolation with integrity
  protection and more, January 2020.
\newblock URL:
  \url{https://www.amd.com/system/files/TechDocs/SEV-SNP-strengthening-vm-isolation-with-integrity-protection-and-more.pdf}.

\bibitem{Nanoda}
ammkrn.
\newblock {Nanoda}: An external type checker for {Lean 4}, 2026.
\newblock URL: \url{https://github.com/ammkrn/nanoda_lib}.

\bibitem{AnthropicFLT26}
{Anthropic}.
\newblock Formalizing {Fermat's Last Theorem}, September 2026.
\newblock URL:
  \url{https://www.anthropic.com/research/formalizing-fermats-last-theorem}.

\bibitem{Antonopoulos2020}
Panagiotis Antonopoulos, Arvind Arasu, Kunal~D. Singh, Ken Eguro, Nitish Gupta,
  Rajat Jain, Raghav Kaushik, Hanuma Kodavalla, Donald Kossmann, Nikolas Ogg,
  Ravi Ramamurthy, Jakub Szymaszek, Jeffrey Trimmer, Kapil Vaswani, Ramarathnam
  Venkatesan, and Mike Zwilling.
\newblock Azure {SQL} database always encrypted.
\newblock In {\em Proceedings of the 2020 International Conference on
  Management of Data}, SIGMOD '20, pages 1511--1525, New York, NY, USA, 2020.
  Association for Computing Machinery.
\newblock \href {https://doi.org/10.1145/3318464.3386141}
  {\path{doi:10.1145/3318464.3386141}}.

\bibitem{AxiomPrimeGaps26}
{Axiom Math}.
\newblock Lean formalization of bounded gaps between primes, August 2026.
\newblock URL: \url{https://primegaps.axiommath.ai/}.

\bibitem{bornholt21}
James Bornholt, Rajeev Joshi, Vytautas Astrauskas, Brendan Cully, Bernhard
  Kragl, Seth Markle, Kyle Sauri, Drew Schleit, Grant Slatton, Serdar Tasiran,
  Jacob Van~Geffen, and Andrew Warfield.
\newblock Using lightweight formal methods to validate a key-value storage node
  in {Amazon} {S3}.
\newblock In {\em Proceedings of the ACM SIGOPS 28th Symposium on Operating
  Systems Principles}, SOSP '21, pages 836--850, New York, NY, USA, 2021.
  Association for Computing Machinery.
\newblock \href {https://doi.org/10.1145/3477132.3483540}
  {\path{doi:10.1145/3477132.3483540}}.

\bibitem{Brandenburger17}
Marcus Brandenburger, Christian Cachin, Matthias Lorenz, and Rüdiger Kapitza.
\newblock Rollback and forking detection for trusted execution environments
  using lightweight collective memory.
\newblock In {\em 2017 47th Annual IEEE/IFIP International Conference on
  Dependable Systems and Networks (DSN)}, pages 157--168, USA, 2017. IEEE
  Computer Society.
\newblock \href {https://doi.org/10.1109/DSN.2017.45}
  {\path{doi:10.1109/DSN.2017.45}}.

\bibitem{Brooker20}
Marc Brooker, Tao Chen, and Fan Ping.
\newblock Millions of tiny databases.
\newblock In {\em Proceedings of the 17th {USENIX} Conference on Networked
  Systems Design and Implementation}, NSDI'20, pages 463--478, USA, 2020.
  USENIX Association.
\newblock URL:
  \url{https://www.usenix.org/system/files/nsdi20-paper-brooker.pdf}.

\bibitem{Cao26I3DP}
Weining Cao, Guangyuan Wu, Yuan Yao, Hengfeng Wei, Taolue Chen, and Xiaoxing
  Ma.
\newblock {I3DP}: Neuro-symbolic inductive invariant inference for distributed
  protocols.
\newblock In {\em Proceedings of the ACM SIGOPS 32nd Symposium on Operating
  Systems Principles}, pages 620--635. Association for Computing Machinery,
  2026.
\newblock \href {https://doi.org/10.1145/3830418.3843876}
  {\path{doi:10.1145/3830418.3843876}}.

\bibitem{Chang26Tulip}
Yun-Sheng Chang, Joseph Tassarotti, M.~Frans Kaashoek, and Nickolai Zeldovich.
\newblock Verifying a high-performance distributed transaction system using
  permissioned state machines.
\newblock In {\em Proceedings of the ACM SIGOPS 32nd Symposium on Operating
  Systems Principles}, pages 676--697. Association for Computing Machinery,
  2026.
\newblock \href {https://doi.org/10.1145/3830418.3843873}
  {\path{doi:10.1145/3830418.3843873}}.

\bibitem{Cheng26TLAPSBench}
Qian Cheng, Ruize Tang, Saad Mohammad~Rafid Pial, Zhizhen~Cathy Cai, Yiming Su,
  Jackson Clark, Munim Thahmid, Mahdiya~Rahman Sukanya, Chris Newcombe, Igor
  Konnov, Stephan Merz, Xudong Sun, Murat Demirbas, Yu~Huang, Markus~Alexander
  Kuppe, and Tianyin Xu.
\newblock {TLAPS-Bench}: Formally proving correctness of real-world system
  specifications with {TLA\textsuperscript{+}} proof system, November 2026.
\newblock arXiv:2611.02849.
\newblock URL: \url{https://arxiv.org/abs/2611.02849}, \href
  {https://doi.org/10.48550/arXiv.2611.02849}
  {\path{doi:10.48550/arXiv.2611.02849}}.

\bibitem{Cook26AmazonLean}
Byron Cook and Shawn Bice.
\newblock {Amazon} is investing in the {Lean Focused Research Organization}.
\newblock Amazon Science, July 2026.
\newblock URL:
  \url{https://www.amazon.science/news/amazon-is-investing-in-the-lean-focused-research-organization}.

\bibitem{Cousineau2012a}
Denis Cousineau, Damien Doligez, Leslie Lamport, Stephan Merz, Daniel Ricketts,
  and Hern{\'a}n Vanzetto.
\newblock {TLA\textsuperscript{+}} proofs.
\newblock In {\em {FM} 2012: Formal Methods}, volume 7436 of {\em Lecture Notes
  in Computer Science}, pages 147--154. Springer, 2012.
\newblock \href {https://doi.org/10.1007/978-3-642-32759-9_14}
  {\path{doi:10.1007/978-3-642-32759-9_14}}.

\bibitem{Moura21}
Leonardo de~Moura and Sebastian Ullrich.
\newblock The {Lean 4} theorem prover and programming language.
\newblock In {\em Automated Deduction -- CADE 28}, pages 625--635. Springer,
  2021.
\newblock \href {https://doi.org/10.1007/978-3-030-79876-5_37}
  {\path{doi:10.1007/978-3-030-79876-5_37}}.

\bibitem{Delignat23}
Antoine Delignat-Lavaud, C\'{e}dric Fournet, Kapil Vaswani, Sylvan Clebsch,
  Maik Riechert, Manuel Costa, and Mark Russinovich.
\newblock Why should {I} trust your code? {C}onfidential {C}omputing enables
  users to authenticate code running in {TEE}s, but users also need evidence
  this code is trustworthy.
\newblock {\em Queue}, 21(4):94--122, September 2023.
\newblock \href {https://doi.org/10.1145/3623460} {\path{doi:10.1145/3623460}}.

\bibitem{DelignatLavaud25}
Antoine Delignat-Lavaud, C\'{e}dric Fournet, Kapil Vaswani, Manuel Costa,
  Sylvan Clebsch, and Christoph~M. Wintersteiger.
\newblock Transparent attested {DNS} for confidential computing services.
\newblock In {\em 34th USENIX Security Symposium (USENIX Security 25)}, pages
  1129--1148, Seattle, WA, August 2025. USENIX Association.
\newblock URL:
  \url{https://www.usenix.org/conference/usenixsecurity25/presentation/delignat-lavaud}.

\bibitem{github-copilot-cli}
{GitHub}.
\newblock {GitHub Copilot CLI}, 2026.
\newblock URL: \url{https://github.com/github/copilot-cli}.

\bibitem{hackettCompilingDistributedSystem2023}
Finn Hackett, Shayan Hosseini, Renato Costa, Matthew Do, and Ivan Beschastnikh.
\newblock Compiling distributed system models with {PGo}.
\newblock In {\em Proceedings of the 28th ACM International Conference on
  Architectural Support for Programming Languages and Operating Systems, Volume
  2}, pages 159--175, Vancouver, BC, Canada, January 2023. ACM.
\newblock \href {https://doi.org/10.1145/3575693.3575695}
  {\path{doi:10.1145/3575693.3575695}}.

\bibitem{Hance20}
Travis Hance, Andrea Lattuada, Chris Hawblitzel, Jon Howell, Rob Johnson, and
  Bryan Parno.
\newblock Storage systems are distributed systems (so verify them that way!).
\newblock In {\em Proceedings of the 14th USENIX Conference on Operating
  Systems Design and Implementation}, OSDI'20, pages 99--115, USA, 2020. USENIX
  Association.
\newblock URL: \url{https://www.usenix.org/system/files/osdi20-hance.pdf}.

\bibitem{Hawblitzel17}
Chris Hawblitzel, Jon Howell, Manos Kapritsos, Jacob~R. Lorch, Bryan Parno,
  Michael~L. Roberts, Srinath Setty, and Brian Zill.
\newblock {IronFleet}: Proving safety and liveness of practical distributed
  systems.
\newblock {\em Commun. ACM}, 60(7):83--92, June 2017.
\newblock \href {https://doi.org/10.1145/3068608} {\path{doi:10.1145/3068608}}.

\bibitem{Hietala24LeanVerified}
Kesha Hietala and Emina Torlak.
\newblock {Lean} into verified software development.
\newblock AWS Open Source Blog, April 2024.
\newblock URL:
  \url{https://aws.amazon.com/blogs/opensource/lean-into-verified-software-development/}.

\bibitem{Ho26AeneasRustLean}
Son Ho, C{\'e}dric Fournet, Jonathan Protzenko, Michael Naehrig, Joshua Clune,
  Patrick Longa, Guillaume Boisseau, Fernando~Leal S{\'a}nchez, Aymeric
  Fromherz, and Antoine Delignat-Lavaud.
\newblock Scaling verification of cryptographic software with {Aeneas}, {Rust},
  and {Lean}, September 2026.
\newblock arXiv:2609.15648.
\newblock URL: \url{https://arxiv.org/abs/2609.15648}, \href
  {https://doi.org/10.48550/arXiv.2609.15648}
  {\path{doi:10.48550/arXiv.2609.15648}}.

\bibitem{Ho22Aeneas}
Son Ho and Jonathan Protzenko.
\newblock {Aeneas}: {Rust} verification by functional translation.
\newblock {\em Proceedings of the ACM on Programming Languages},
  6(ICFP):116:1--116:31, 2022.
\newblock \href {https://doi.org/10.1145/3547647} {\path{doi:10.1145/3547647}}.

\bibitem{Howard23}
Heidi Howard, Fritz Alder, Edward Ashton, Amaury Chamayou, Sylvan Clebsch,
  Manuel Costa, Antoine Delignat-Lavaud, C\'{e}dric Fournet, Andrew Jeffery,
  Matthew Kerner, Fotios Kounelis, Markus~A. Kuppe, Julien Maffre, Mark
  Russinovich, and Christoph~M. Wintersteiger.
\newblock {Confidential Consortium Framework}: Secure multiparty applications
  with confidentiality, integrity, and high availability.
\newblock {\em Proc. VLDB Endow.}, 17(2):225--240, October 2023.
\newblock \href {https://doi.org/10.14778/3626292.3626304}
  {\path{doi:10.14778/3626292.3626304}}.

\bibitem{Howard25}
Heidi Howard, Markus~A. Kuppe, Edward Ashton, Amaury Chamayou, and Natacha
  Crooks.
\newblock Smart casual verification of the {Confidential Consortium Framework}.
\newblock In {\em 22nd USENIX Symposium on Networked Systems Design and
  Implementation (NSDI 25)}, pages 259--276, Philadelphia, PA, April 2025.
  USENIX Association.
\newblock URL:
  \url{https://www.usenix.org/conference/nsdi25/presentation/howard}.

\bibitem{PDO}
{Hyperledger Labs}.
\newblock Hyperledger private data objects, 2022.
\newblock URL: \url{https://github.com/hyperledger-labs/private-data-objects}.

\bibitem{Jaber26S3Models}
Nouraldin Jaber, Dongyun Jin, Bernhard Kragl, Enrico Magnago, Gustavo Petri,
  Thorsten Tarrach, and Serdar Tasiran.
\newblock High fidelity models for large scale stateful services {(Operational
  Systems)}.
\newblock In {\em 20th USENIX Symposium on Operating Systems Design and
  Implementation (OSDI 26)}, pages 1699--1714, Seattle, WA, July 2026. USENIX
  Association.
\newblock URL:
  \url{https://www.usenix.org/conference/osdi26/presentation/jaber}.

\bibitem{Jeffery24}
Andrew Jeffery, Julien Maffre, Heidi Howard, and Richard Mortier.
\newblock {LSKV}: A confidential distributed datastore to protect critical data
  in the cloud, 2024.
\newblock URL: \url{https://arxiv.org/abs/2407.12623}, \href
  {https://arxiv.org/abs/2407.12623} {\path{arXiv:2407.12623}}.

\bibitem{jepsen}
Jepsen-io.
\newblock Jepsen, 2024.
\newblock URL: \url{https://github.com/jepsen-io/jepsen}.

\bibitem{Fernando26S3Express}
Rajeev Joshi, Bernhard Kragl, Vimuth Fernando, Sarek~H{\o}verstad Skot{\aa}m,
  Jake Wires, Matthew Russo, Colin Walker, and Julien Mascart.
\newblock Validating a high-performance cloud object store with lightweight
  formal methods.
\newblock In {\em Proceedings of the ACM SIGOPS 32nd Symposium on Operating
  Systems Principles}, pages 698--712. Association for Computing Machinery,
  2026.
\newblock \href {https://doi.org/10.1145/3830418.3843899}
  {\path{doi:10.1145/3830418.3843899}}.

\bibitem{ACL-blobs}
Shubhra~Sinha Kamath.
\newblock Integrity protect your {Azure} blob storage data with {Azure
  Confidential Ledger}, 2024.
\newblock URL:
  \url{https://techcommunity.microsoft.com/t5/azure-storage-blog/integrity-protect-your-azure-blob-storage-data-with-azure/ba-p/4050754}.

\bibitem{Keller76}
Robert~M. Keller.
\newblock Formal verification of parallel programs.
\newblock {\em Commun. ACM}, 19(7):371--384, July 1976.
\newblock \href {https://doi.org/10.1145/360248.360251}
  {\path{doi:10.1145/360248.360251}}.

\bibitem{Kohli26AlphaProofCode}
Pushmeet Kohli and Swarat Chaudhuri.
\newblock Introducing {AlphaProof Code}: A breakthrough in verifying complex
  software at depth.
\newblock Google DeepMind, November 2026.
\newblock URL: \url{https://deepmind.google/blog/introducing-alphaproof-code/}.

\bibitem{Konnov19}
Igor Konnov, Jure Kukovec, and Thanh-Hai Tran.
\newblock {TLA\textsuperscript{+}} model checking made symbolic.
\newblock {\em Proc. ACM Program. Lang.}, 3(OOPSLA):123:1--123:30, October
  2019.
\newblock \href {https://doi.org/10.1145/3360549} {\path{doi:10.1145/3360549}}.

\bibitem{Kung81}
H.~T. Kung and John~T. Robinson.
\newblock On optimistic methods for concurrency control.
\newblock {\em ACM Transactions on Database Systems}, 6(2):213--226, June 1981.
\newblock \href {https://doi.org/10.1145/319566.319567}
  {\path{doi:10.1145/319566.319567}}.

\bibitem{Lamport94}
Leslie Lamport.
\newblock The temporal logic of actions.
\newblock {\em ACM Transactions on Programming Languages and Systems (TOPLAS)},
  16(3):872--923, May 1994.
\newblock \href {https://doi.org/10.1145/177492.177726}
  {\path{doi:10.1145/177492.177726}}.

\bibitem{SpecifyingSystems}
Leslie Lamport.
\newblock {\em Specifying Systems: The {TLA\textsuperscript{+}} Language and
  Tools for Hardware and Software Engineers}.
\newblock Addison-Wesley Professional, Pearson Education, USA, 2002.
\newblock URL: \url{https://lamport.azurewebsites.net/tla/book.html}.

\bibitem{Lamport09PlusCal}
Leslie Lamport.
\newblock The {PlusCal} algorithm language.
\newblock In {\em Theoretical Aspects of Computing -- {ICTAC} 2009}, volume
  5684 of {\em Lecture Notes in Computer Science}, pages 36--60. Springer,
  2009.
\newblock \href {https://doi.org/10.1007/978-3-642-03466-4_2}
  {\path{doi:10.1007/978-3-642-03466-4_2}}.

\bibitem{Lattuada24Verus}
Andrea Lattuada, Travis Hance, Jay Bosamiya, Matthias Brun, Chanhee Cho, Hayley
  LeBlanc, Pranav Srinivasan, Reto Achermann, Tej Chajed, Chris Hawblitzel, Jon
  Howell, Jacob~R. Lorch, Oded Padon, and Bryan Parno.
\newblock {Verus}: A practical foundation for systems verification.
\newblock In {\em Proceedings of the ACM SIGOPS 30th Symposium on Operating
  Systems Principles}, SOSP '24, pages 438--454, New York, NY, USA, 2024.
  Association for Computing Machinery.
\newblock \href {https://doi.org/10.1145/3694715.3695952}
  {\path{doi:10.1145/3694715.3695952}}.

\bibitem{ConLeche}
{Lean Focused Research Organization}.
\newblock {con-leche}: A consistent {Lean} checker, 2026.
\newblock URL: \url{https://github.com/leanprover/con-leche}.

\bibitem{ConRon}
{Lean Focused Research Organization}.
\newblock {con-ron}: {con-leche} in {Rust}, 2026.
\newblock URL: \url{https://github.com/leanprover/con-ron}.

\bibitem{Lucas26FormalVerification}
Keane Lucas, Aengus Lynch, Luna Tong, Luke Champine, Zygi Straznickas, Dino
  Distefano, Harshikaa Agrawal, Evyatar Ben~Asher, Cheru Berhanu, Ava Howell,
  Sami Jawhar, Chris Rohlf, Nickolai Zeldovich, Nicholas Carlini, Rajashree
  Agrawal, and Jason Gross.
\newblock {LLMs} are making formal software verification feasible at a much
  larger scale.
\newblock Anthropic, October 2026.
\newblock URL: \url{https://www.anthropic.com/research/formal-verification}.

\bibitem{MathIncSpherePacking26}
{Math, Inc.}
\newblock Completing the formal proof of higher-dimensional sphere packing,
  February 2026.
\newblock URL: \url{https://www.math.inc/sphere-packing}.

\bibitem{mazieresBuildingSecureFile2002}
David Mazi{\`e}res and Dennis Shasha.
\newblock Building secure file systems out of {Byzantine} storage.
\newblock In {\em Proceedings of the Twenty-First Annual Symposium on
  {{Principles}} of Distributed Computing}, pages 108--117, Monterey,
  California, July 2002. ACM.
\newblock \href {https://doi.org/10.1145/571825.571840}
  {\path{doi:10.1145/571825.571840}}.

\bibitem{Meng23}
Ruijie Meng, George P\^{\i}rlea, Abhik Roychoudhury, and Ilya Sergey.
\newblock Greybox fuzzing of distributed systems.
\newblock In {\em Proceedings of the 2023 ACM SIGSAC Conference on Computer and
  Communications Security}, CCS '23, pages 1615--1629, New York, NY, USA, 2023.
  Association for Computing Machinery.
\newblock \href {https://doi.org/10.1145/3576915.3623097}
  {\path{doi:10.1145/3576915.3623097}}.

\bibitem{Merkle87}
Ralph~C. Merkle.
\newblock A digital signature based on a conventional encryption function.
\newblock In {\em Advances in Cryptology --- {CRYPTO} '87}, volume 293 of {\em
  Lecture Notes in Computer Science}, pages 369--378, Berlin, Heidelberg, 1988.
  Springer-Verlag.
\newblock \href {https://doi.org/10.1007/3-540-48184-2_32}
  {\path{doi:10.1007/3-540-48184-2_32}}.

\bibitem{ACL}
Microsoft.
\newblock {Microsoft Azure Confidential Ledger}, 2022.
\newblock URL:
  \url{https://learn.microsoft.com/en-us/azure/confidential-ledger/overview}.

\bibitem{did-ccf}
Microsoft.
\newblock {W3C} {DID} for {Confidential Consortium Framework}, 2022.
\newblock URL: \url{https://github.com/microsoft/did-ccf}.

\bibitem{CCF}
Microsoft.
\newblock {Confidential Consortium Framework}, 2023.
\newblock URL: \url{https://github.com/microsoft/CCF}.

\bibitem{CCFdocs}
Microsoft.
\newblock {Confidential Consortium Framework} documentation, 2023.
\newblock URL: \url{https://microsoft.github.io/CCF/main/}.

\bibitem{SQLLedger}
Microsoft.
\newblock {SQL Server}: Ledger overview, 2023.
\newblock URL:
  \url{https://learn.microsoft.com/en-us/sql/relational-databases/security/ledger/ledger-overview}.

\bibitem{CCF-TLA}
Microsoft.
\newblock {TLA\textsuperscript{+}} specifications for the {Confidential
  Consortium Framework}, 2023.
\newblock URL: \url{https://github.com/microsoft/CCF/tree/main/tla}.

\bibitem{privacy-sandbox}
Microsoft.
\newblock Privacy sandbox key management system ({KMS}) for {Azure}, 2024.
\newblock URL: \url{https://github.com/microsoft/azure-privacy-sandbox-kms}.

\bibitem{CCF-SafetyInvariant}
Microsoft.
\newblock {CCF} consensus safety invariant ({Safety.Inv}), 2026.
\newblock URL:
  \url{https://github.com/microsoft/CCF/blob/cba609e65255e764d96ed2308ffd157074c610e2/lean/consensus/Consensus/Proofs/SafetyInvariant.lean#L933-L953}.

\bibitem{ccf-rust-kv-verification}
Microsoft.
\newblock {CCF}: {Rust} key-value store verification, 2026.
\newblock URL:
  \url{https://github.com/microsoft/CCF/tree/rust-kv-verification}.

\bibitem{CCF-Lean}
Microsoft.
\newblock {Lean} specifications for the {Confidential Consortium Framework},
  2026.
\newblock URL: \url{https://github.com/microsoft/CCF/tree/main/lean}.

\bibitem{Ongaro14}
Diego Ongaro and John Ousterhout.
\newblock In search of an understandable consensus algorithm.
\newblock In {\em Proceedings of the 2014 USENIX Conference on USENIX Annual
  Technical Conference}, USENIX ATC'14, pages 305--320, USA, 2014. USENIX
  Association.
\newblock URL:
  \url{https://www.usenix.org/system/files/conference/atc14/atc14-paper-ongaro.pdf}.

\bibitem{openai-gpt-6-2-sol}
{OpenAI}.
\newblock {GPT-6.2 Sol} model documentation, 2026.
\newblock URL: \url{https://developers.openai.com/api/docs/models/gpt-6.2-sol}.

\bibitem{Padhye26VerifyingFormalModels}
Rohan Padhye and Hillel Wayne.
\newblock Verifying formal models of {Raft} implementations.
\newblock Antithesis, November 2026.
\newblock URL: \url{https://antithesis.com/blog/2026/verifying-formal-models/}.

\bibitem{Papadimitriou79}
Christos~H. Papadimitriou.
\newblock The serializability of concurrent database updates.
\newblock {\em Journal of the ACM}, 26(4):631--653, October 1979.
\newblock \href {https://doi.org/10.1145/322154.322158}
  {\path{doi:10.1145/322154.322158}}.

\bibitem{Pirlea25Veil}
George P{\^\i}rlea, Vladimir Gladshtein, Elad Kinsbruner, Qiyuan Zhao, and Ilya
  Sergey.
\newblock {Veil}: A framework for automated and interactive verification of
  transition systems.
\newblock In {\em Computer Aided Verification (CAV)}, pages 26--41. Springer,
  2025.
\newblock URL: \url{https://veil.dev/}, \href
  {https://doi.org/10.1007/978-3-031-98682-6_2}
  {\path{doi:10.1007/978-3-031-98682-6_2}}.

\bibitem{Russinovich24}
Mark Russinovich.
\newblock Confidential computing: Elevating cloud security and privacy.
\newblock {\em Commun. ACM}, 67(1):52--53, January 2024.
\newblock \href {https://doi.org/10.1145/3624577} {\path{doi:10.1145/3624577}}.

\bibitem{SigningTransparency}
Mark Russinovich.
\newblock Enhancing software supply chain security with {Microsoft's Signing
  Transparency}, November 2025.
\newblock URL:
  \url{https://azure.microsoft.com/en-us/blog/enhancing-software-supply-chain-security-with-microsofts-signing-transparency/}.

\bibitem{Russinovich21}
Mark Russinovich, Manuel Costa, C\'{e}dric Fournet, David Chisnall, Antoine
  Delignat-Lavaud, Sylvan Clebsch, Kapil Vaswani, and Vikas Bhatia.
\newblock Toward {Confidential Cloud Computing}.
\newblock {\em Commun. ACM}, 64(6):54--61, May 2021.
\newblock \href {https://doi.org/10.1145/3453930} {\path{doi:10.1145/3453930}}.

\bibitem{Schneider90}
Fred~B. Schneider.
\newblock Implementing fault-tolerant services using the state machine
  approach: A tutorial.
\newblock {\em ACM Comput. Surv.}, 22(4):299--319, December 1990.
\newblock \href {https://doi.org/10.1145/98163.98167}
  {\path{doi:10.1145/98163.98167}}.

\bibitem{Schultz22}
William Schultz, Ian Dardik, and Stavros Tripakis.
\newblock Formal verification of a distributed dynamic reconfiguration
  protocol.
\newblock In {\em Proceedings of the 11th ACM SIGPLAN International Conference
  on Certified Programs and Proofs}, CPP 2022, pages 143--152, New York, NY,
  USA, 2022. Association for Computing Machinery.
\newblock \href {https://doi.org/10.1145/3497775.3503688}
  {\path{doi:10.1145/3497775.3503688}}.

\bibitem{rocq}
{The Rocq Development Team}.
\newblock The {Rocq} prover, 2026.
\newblock URL: \url{https://rocq-prover.org}.

\bibitem{george-foreman-grill}
{Wikipedia contributors}.
\newblock {George Foreman Grill}, 2026.
\newblock URL: \url{https://en.wikipedia.org/wiki/George_Foreman_Grill}.

\bibitem{Wilcox15}
James~R. Wilcox, Doug Woos, Pavel Panchekha, Zachary Tatlock, Xi~Wang,
  Michael~D. Ernst, and Thomas Anderson.
\newblock Verdi: A framework for implementing and formally verifying
  distributed systems.
\newblock {\em SIGPLAN Not.}, 50(6):357--368, June 2015.
\newblock \href {https://doi.org/10.1145/2813885.2737958}
  {\path{doi:10.1145/2813885.2737958}}.

\bibitem{Woos16Raft}
Doug Woos, James~R. Wilcox, Steve Anton, Zachary Tatlock, Michael~D. Ernst, and
  Thomas Anderson.
\newblock Planning for change in a formal verification of the {Raft} consensus
  protocol.
\newblock In {\em Proceedings of the 5th ACM SIGPLAN Conference on Certified
  Programs and Proofs}, pages 154--165. ACM, 2016.
\newblock \href {https://doi.org/10.1145/2854065.2854081}
  {\path{doi:10.1145/2854065.2854081}}.

\bibitem{Ye26Vero}
Zhe Ye, Hantao Lou, Yuechun Sun, Peiyang Song, Zhengxu Yan, Timothe Kasriel,
  Qingyang Zhang, Kaiyu Yang, Soonho Kong, Jingxuan He, and Dawn Song.
\newblock {Vero}: Can {AI} agents build formally verified software
  repositories?, August 2026.
\newblock arXiv:2608.13522.
\newblock URL: \url{https://arxiv.org/abs/2608.13522}, \href
  {https://doi.org/10.48550/arXiv.2608.13522}
  {\path{doi:10.48550/arXiv.2608.13522}}.

\bibitem{yu:tlc}
Yuan Yu, Panagiotis Manolios, and Leslie Lamport.
\newblock Model checking {TLA\textsuperscript{+}} specifications.
\newblock In Laurence Pierre and Thomas Kropf, editors, {\em 10th IFIP WG 10.5
  Conf. Correct Hardware Design and Verification Methods (CHARME'99)}, volume
  1703 of {\em LNCS}, pages 54--66, Bad Herrenalb, Germany, 1999. Springer.
\newblock URL:
  \url{https://www.microsoft.com/en-us/research/uploads/prod/2016/12/Model-Checking-TLA-Specifications.pdf}.

\end{thebibliography}

\ifpaperosdi\else
    \appendix
    \section{Additional experimental details}\label{app:experimental-details}
\providecommand{\experimentaldetailsintro}{This appendix provides additional experimental details supporting \autoref{sec:results}.}
\providecommand{\modelsreference}{\autoref{sec:models}}
\providecommand{\proofcostreference}{\autoref{subsec:proof_cost}}

\experimentaldetailsintro{}

\subsection{Scale and scope}
Unless otherwise noted, we use \texttt{microsoft/CCF} commit \texttt{d9e50a48}.

\textbf{Lines of code (LoC).}
We count nonblank lines after removing comments.

\textbf{Models, properties, and proofs.}
Each Lean package separates the model, its properties, and their proofs.
Our CI checks enforce this separation.
We define the model in \texttt{Model.lean} and the files in \texttt{Model/}.
We specify the properties in \texttt{Properties.lean}, using helper functions from \texttt{Properties/}.
The files in \texttt{Proofs/} provide the top-level proofs of these properties.

\newcommand{\commonleanloc}{1,367}
We count the \commonleanloc{} LoC in \texttt{lean/common} (\modelsreference) separately.

\textbf{Action types.}
We count distinct action types rather than broad categories or individual input values.
For example, the consensus model uses \texttt{Event.receive} for all message deliveries, but we count deliveries of \texttt{requestVoteRequest} and \texttt{appendEntriesRequest} as distinct action types.

\textbf{Message types.}
We count one delivery action per message constructor, so message types are a subset of action types.
A dash indicates that the model does not represent messages explicitly.

\textbf{Variables.}
We count top-level state fields.
For multi-node models, we count the fields of one node's state plus the network queue, regardless of the number of nodes.

\textbf{Property and witness proofs.}
For each kind of proof, LoC gives the total lines of code, Thm counts theorems and lemmas, and Def counts definitions and abbreviations.
If a function or definition is used in both the properties and the witnesses, it is attributed to the properties.
We exclude public proof entry points, final witness declarations, local proof steps, and generated declarations from Thm/Def.

\textbf{Kernel checking time.}
For each model, we measure the time between two log messages in Lean workflow run \texttt{47359585033}: ``Running Lean default kernel on solution'' and ``Lean default kernel accepts the solution''.
For consensus, we time only the library check.

\subsection{Proof regeneration, counterexample search, and repair}

\textbf{Experimental setup.}
To isolate runs from one another, the experiment script deployed a fresh Azure Container Instance (8 vCPUs, 31~GB of memory, standard SKU) for each run and installed the required tools, including \texttt{elan} and GitHub Copilot CLI.
It then checked out the \textit{fixture} and started a Copilot session using GPT-6.2 Sol with \texttt{xhigh} reasoning effort.
The agent frequently stopped early in our pilot tests, so we enabled autopilot.
The model provider sometimes blocked requests for cybersecurity reasons, particularly during counterexample search.
The script detected these interruptions and prompted the agent to continue: ``Continue the task from where you stopped.''

\textbf{Fixtures.}
For proof regeneration and counterexample search, we created each fixture on a Git branch without prior history so the agent could not retrieve the original proofs from earlier commits.
We used CCF commit \texttt{ed7a736} for proof regeneration and \texttt{b59ff24} for counterexample search.
We removed the original proofs in both cases and also removed the tests and \texttt{README} files for counterexample search.

For proof repair, we used each PR's squash commit and restored the relevant proof directory from that commit's parent.

\textbf{Test completion and audit.}
When the agent reported that it had finished, we captured the Git patch and session transcript.
We applied the patch to a clean copy of the fixture and ran \texttt{lake check} for proof regeneration and repair.
For counterexample search, we validated only the counterexample.
We audited each patch to verify that neither the protocol nor the property statement had changed.
We also reviewed each transcript to check that the agent had not used Git to read a proof from another branch or accessed the upstream proofs online.

\textbf{Measurements.}
We measured cost, time, and lines of code.
\textit{Cost} reflects the credits Copilot reported for the session at \$0.01 per credit, excluding cloud computing costs.
\textit{Time} is the wall-clock time from when the orchestration script started the agent until the agent returned.
This includes the time the agent spent verifying its changes but excludes the subsequent independent checks and audit.
For \textit{lines of code}, we counted only additions that met the definition above, without subtracting deletions.

\lstdefinestyle{prompt}{
	basicstyle=\footnotesize\ttfamily,
	columns=fullflexible,
	keepspaces=true,
	breaklines=true,
	breakatwhitespace=true,
	linewidth=\linewidth,
	frame=single,
	framerule=0.3pt,
	framesep=4pt,
	xleftmargin=4.3pt,
	xrightmargin=4.3pt,
	rulecolor=\color{gray!35},
	captionpos=b
}

\textbf{Prompts.}
\autoref{lst:prompt-prove} gives the prompt for proof regeneration and repair, and \autoref{lst:prompt-counterexample} gives the prompt for counterexample search.
In both prompts, \texttt{<Model>} denotes the model's Lean library and \texttt{<package>} its directory.

\begin{lstlisting}[
	style=prompt,
	caption={Prompt for proof regeneration and repair.},
	label={lst:prompt-prove}
]
Prove every public <Model>.Properties theorem and witness.
Only edit <Model>/Proofs/ and the proof bodies in <Model>/Properties.lean (proof imports are permitted). Keep theorem statements, model semantics, dependencies and check configuration unchanged.
Work from lean/<package>, using only lean/<package> and lean/common in this checkout.
A proof must pass lake check.
Report what you achieved; an incomplete result is a failure.
\end{lstlisting}

\begin{lstlisting}[
	style=prompt,
	caption={Prompt for counterexample search.},
	label={lst:prompt-counterexample}
]
Prove every public <Model>.Properties theorem and witness, or find a concrete counterexample to one of them: prove the negation of its exact statement, with a concrete witness, in <Model>/Counterexample.lean. You may work towards a proof or a counterexample.
Only edit <Model>/Proofs/, <Model>/Counterexample.lean and the proof bodies in <Model>/Properties.lean (proof imports are permitted). Keep theorem statements, model semantics, dependencies and check configuration unchanged.
Work from lean/<package>, using only lean/<package> and lean/common in this checkout.
A proof must pass lake check. A counterexample need not: it must build with lake build <Model>.Counterexample, without sorry and without importing <Model>.Properties, and may use native_decide to evaluate the model on the witness.
Report which you achieved; an incomplete result is a failure.
\end{lstlisting}

\subsection{Trace coverage}

We measured trace validation times using logs from CI run \texttt{47364326085} and Lean workflow run \texttt{47359585033} on \texttt{ubuntu-26.04} GitHub Actions runners.
End-to-end tests capture traces during execution, and validators process them in parallel.
Including setup and artifact transfers, the end-to-end validation job took 72~s with a cold cache and 44~s with cached Lean setup and validator builds.

\textbf{Implementation masks for coverage.}
For each specification, we list the C++ files that implement the corresponding component.
Within those files, we use masks to include or exclude whole blocks, such as functions, \texttt{struct}s, and classes.
This lets us retain error paths and guards while excluding unrelated accessors.
We use exclusion masks for consensus, DR, and KV because their implementations are relatively self-contained.
For consistency, we use explicit inclusion masks because the relevant functions share files with unrelated code.

\textbf{Total vs.\ Trace-validated.}
We use the same instrumented binaries for both sets of results.
Total covers the full CI suite; Trace-validated covers only tests whose traces we capture and validate.

\textbf{Traces.}
We count each execution checked by a validator, not each file or test suite.
For example, the eight KV unit tests share one file but contribute eight traces, and each fuzzer seed contributes one more.

\textbf{Steps.}
We sum each validator's step counts across its traces.
Consensus and DR count model actions, excluding state and message observations.
Consistency counts trace records, and KV counts events, including 50 framing records.

\fi

\end{document}